\documentclass{siamltex}
\date{\today}

\usepackage{amsfonts,amsmath,amssymb,psfrag,graphicx,bbm,mathrsfs,hyperref,url}

\newcommand*{\doi}{doi: \url}                                              

\usepackage[normalem]{ulem}

\def\fin{\ifmmode{\Large$\diamond$}\else{\unskip\nobreak\hfil
    \penalty50\hskip1em\null\nobreak\hfil{\Large$\diamond$}
    \parfillskip=0pt\finalhyphendemerits=0\endgraf}\fi}

\def\be#1#2\ee{\begin{equation}\label{eq:#1}#2\end{equation}}
\def\req#1{{\rm(\ref{eq:#1})}}
\def\bdm  {\begin{displaymath}}
  \def\edm  {\end{displaymath}}
\def\bdmal{\begin{displaymath}\begin{aligned}}
    \def\edmal{\end{aligned}\end{displaymath}}

\mathchardef\Gamma="0100
\mathchardef\Omega="010A
\mathchardef\PhiG="0108
\mathchardef\Lambda="0103
\mathchardef\Sigma="0106

\newcommand{\N}{{\mathord{\mathbb N}}}
\newcommand{\R}{{\mathord{\mathbb R}}}
\newcommand{\C}{{\mathord{\mathbb C}}}

\newcommand{\xx}{\textit{\textbf{x}}}

\newcommand{\E}{{\mathbb E}}
\renewcommand{\P}{{\mathbb P}}

\newcommand{\B}{{\cal B}}

\newcommand{\norm}[1]{\|#1\|}

\newcommand{\scalp}[1]{\langle\,#1\,\rangle}

\newcommand{\rmd}{\,\mathrm{d}}

\newcommand{\dt}{\rmd t}
\newcommand{\dx}{\rmd x}
\newcommand{\dy}{\rmd y}

\newcommand{\eps}{\varepsilon}

\newcommand{\omegahat}{{\widehat{\omega}}}

\newcommand{\tvn}{{\widetilde v}_n}

\def\dom#1{{\mathcal D}(#1)}

\def\req#1{{\rm(\ref{eq:#1})}}

\def\wto      {\rightharpoonup}
\makeatletter
\newcommand{\dupdots}{\mathinner{\mkern1mu\raise\p@
    \vbox{\kern7\p@\hbox{.}}\mkern2mu
    \raise4\p@\hbox{.}\mkern2mu\raise7\p@\hbox{.}\mkern1mu}}
\makeatother
\makeatletter
\newcount\c@MaxMatrixCols \c@MaxMatrixCols=10

\makeatother

\def\thbsp{\hspace*{-0.2ex}}

\newcommand{\gC}{\mathcal{C}}
\newcommand{\gT}{\mathcal{T}}
\newcommand{\gB}{\mathcal{B}}
\newcommand{\gK}{\mathcal{K}}
\newcommand{\gR}{\mathcal{R}}

\newcommand{\gCC}{\mathfrak{C}}
\newcommand{\gTT}{\mathfrak{T}}

 {\endMakeFramed}

\newcommand{\ud}{{u^\dagger\thbsp}}

\newcommand{\utilde}{{\widetilde u}}

\newcommand{\phitilde}{{\widetilde\phi}}

\newcommand{\U}{{{\mathscr U}_\eps(\ud)}}

\newcommand{\ULJ}{{{\mathscr U}_{\text{\tiny\rm LJ}}}}
\newcommand{\V}{{{\mathscr V}}}

\newcommand{\X}{{\mathscr X}}

\newcommand{\K}{{\cal K}}

\newcommand{\dxx}{\rmd\xx}

\newcommand{\cbeta}{c_\beta}

\makeatletter
\renewcommand\@biblabel[1]{#1.}
\makeatother

\title{Spectral analysis of the linearized\\ Henderson problem}
\author{Fabio Frommer\thanks{Department of Mathematical Sciences, Chalmers University of Technology and University of Gothenburg, 412\,96 Gothenburg, Sweden.}
        \and Martin Hanke\thanks{Institut f\"ur Mathematik, 
    Johannes Gutenberg-Universit\"at Mainz, 55099 Mainz, Germany.
    The research leading to this work has been done within the 
    Collaborative Research Center TRR 146; corresponding funding 
    by the DFG is gratefully acknowledged.}}

\begin{document}
\sloppy
\maketitle

\begin{abstract}
The Henderson problem is concerned with the identification of 
the pair interaction, that defines the structural Hamiltonian of a Gibbsian
particle system, using pair statistics of the underlying ensemble 
as given data. The linearized
Henderson problem studies the impact of small perturbations of the pair
potential on the associated pair correlation function. This action is 
defined in terms of a bounded operator in a weighted $L^\infty$ space.
We show that this operator fails to have a bounded inverse and that its
spectrum lies on the nonpositive real line, and we provide bounds for the
corresponding resolvent operator near the origin.
Our analysis is based on cluster expansions of appropriate combinations
of correlation functions of the Gibbs measure.
\end{abstract}


\begin{AMS}
  {\sc 82B21, 60G55, 47B12, 46N55}
\end{AMS}

\hspace*{-0.7em}
{\footnotesize \textbf{Last modified.} \today}

\pagestyle{myheadings}
\thispagestyle{plain}
\markboth{F. FROMMER AND M. HANKE}
{THE LINEARIZED HENDERSON-PROBLEM}

\addtocounter{footnote}{1}

\section{Introduction}
\label{Sec:Introduction}
In this paper we consider ensembles of pairwise interacting particles
in thermodynamic equilibrium, 
where the interaction is given by a symmetric translation invariant potential.
In case this potential only depends on the distance of the particles
Henderson~\cite{Hend74} has argued in 1974 that,
for given values of the density and the temperature of the system, 
two ensembles with different potentials necessarily also have different 
pair statistics, namely different radial distribution functions.

For many years this observation has since been serving as a theoretical basis
for the design of coarse-grained models of complex systems in
computational physics, in that effective forces between the constituents
of such models are being optimized to fit the associated radial distribution 
functions, cf., e.g., Toth~\cite{Toth07} and R\"uhle et al~\cite{RJLKA09}.
Accordingly, if $F$ denotes the nonlinear operator, which maps a pair
potential onto the corresponding radial distribution function~$g$,
the problem of solving the nonlinear equation
\be{Henderson}
   F(u) \,=\, g
\ee
for the unknown potential $u$, when $g$ is given as data,
is known as the (inverse) Henderson problem. 

Since the operator $F$ is not explicitly specified in mathematical terms --
it is only the action of $F$ on $u$, which can be approximated numerically
by a (costly) Monte-Carlo or molecular dynamics simulation -- the 
solution of the Henderson problem can only be found by iteration.
Common algorithms for this purpose are the iterative Boltzmann inversion,
cf.~Soper~\cite{Sope96} and Reith, P\"utz, and M\"uller-Plathe~\cite{RPM03}, 
and the inverse Monte-Carlo iteration by Lyubartsev and Laaksonen~\cite{LyLa95}.
The latter is mathematically equivalent to Newton's method, i.e.,
in each iteration the linearized Henderson problem
\be{linHenderson}
   F'(u)v \,=\, g-F(u)
\ee
at a given approximate potential $u$ is solved for a reasonable update 
direction $v$. 

There is a lot of numerical evidence that the Henderson problem is ill-posed: 
In numerous applications it has been observed that there is a variety of 
different pair potentials, for which the associated particle ensembles have 
almost identical pair statistics, cf., e.g., \cite{RJLKA09} for a general
reference. 
In this case it is to be expected that the linearized problem shares 
this property, i.e., that the Jacobian $F'(u)$ fails to have a bounded inverse. 
In this paper we will show that this is indeed the case for topologies of 
practical relevance.

Triggered by this observation we study further spectral 
properties of the Jacobian of the Henderson map. Using improved and novel
bounds for certain linear combinations of $m$-point correlation functions
associated with the corresponding Gibbs measure in $\R^d$ we are able to show
that the spectrum of the Jacobian is part of the nonpositive real axis, 
and that the appropriate weighted $L^\infty$-resolvent $(\lambda I - F'(u))^{-1}$ 
is bounded by $O(1/|\lambda|)$
as $\lambda$ tends to zero in a sectorial domain that leaves out the 
negative real line. We expect these results to be useful for the design of 
sophisticated strategies for regularizing the linearized Henderson problem. 

The outline of this paper is as follows. In the following section we specify
the mathematical framework of the Henderson problem and recapitulate known
properties of the Jacobian of $F$, for example, that it can be written
as the sum of a convolution, a multiplication, 
and a Fredholm first kind integral operator with a square integrable kernel. 
Our analysis of the spectrum of the Jacobian is based on new findings
regarding qualitative properties of certain range spaces associated with 
these three individual operators. To this end we establish
in Section~\ref{Sec:omega} bounds on the decay of the 
so-called Ursell functions (aka truncated correlation functions) at infinity,
which connect to previous estimates by 
Dorlas, Rebenko, and Savoie~\cite{DRS20}.
These results then provide the grounds to investigate in 
Section~\ref{Sec:range} the range of the Fredholm integral operator. 
In a similar spirit a refined analysis of the correlation functions 
near the origin enables a deeper qualitative understanding of the 
range space of the sum of two of the three operators that make up the Jacobian;
this is the topic of Section~\ref{Sec:x=0}.

With these prerequisites we are able to confirm in Section~\ref{Sec:illposed}
that the Henderson problem is ill-posed by proving 
that perturbations of the pair potential in the vicinity of the 
origin have a negligible impact on the associated radial distribution function.
Finally, in Section~\ref{Sec:resolvent} we turn to the resolvent operator
of the Jacobian. Using the range properties of the three operators
mentioned before we achieve the desired $L^\infty$ estimate for the
resolvent by a remarkable kind of bootstrapping argument.

\section{Setting}
\label{Sec:Setting}
The systems of point-like particles to be considered in the sequel 
live in the full space $\R^d$.
The corresponding interaction of any pair of particles,
sitting at $x_1,x_2\in\R^d$, say, is defined in terms of an 
even pair potential $u=u(x)$, $x\in\R^d$, which only depends 
on the relative position $x=x_1-x_2$ of the two particles.
We assume that this potential belongs to the set $\ULJ$ of 
Lennard-Jones type potentials $u$, cf.~Ruelle~\cite{Ruel69}, which satisfy
\be{LJtype}
\begin{aligned}
   |u(x)| &\,<\, C_0\, |x|^{-\alpha}\,, \quad &|x|&\geq r_0\,, \\[1ex]
    u(x) &\,>\, c_0\,|x|^{-\alpha}\,, \quad &|x|&\leq r_0\,,
\end{aligned}
\ee
for certain real parameters $\alpha>d$, $r_0>0$, and $c_0,C_0>0$.
Lennard-Jones type potentials are stable, i.e., there exists $B>0$, 
depending only on the aforementioned four parameters, such that
\be{B}
   \sum_{i,j=1\atop i<j}^n u(x_i-x_j) \,>\, -Bn
\ee
for every $u$ which satisfies~\req{LJtype}, every $n\in\N$, and every 
$x_1,\dots,x_n\in\R^d$; in particular, this implies that
\be{ulow}
   u(x) \,>\, -2B \qquad \text{for every $x\in\R^d$}\,.
\ee

In mathematical terms an aforementioned ensemble 
is taken to be a realization of a stochastic \emph{Gibbs point process}, 
cf., e.g., \cite{Ruel69}. We will not dwelve into the corresponding theory, 
but we mention that these systems come with two free parameters, 
the so-called \emph{inverse temperature} $\beta>0$ 
and an \emph{activity} $z>0$. 
In this work we stipulate throughout given conditions of the temperature 
(i.e., $\beta$) and the density $\rho>0$ 
(the expected number of particles per volume),
the latter being so small that the system is in the so-called \emph{gas phase}.
This means that there is a unique choice of the activity $z=z(u;\rho,\beta)$,
which realizes this value of the density for the given temperature
and is known to satisfy the
inequality
\be{z}
   z \,<\, z_0 \,:=\, \frac{1}{\cbeta e^{2\beta B+1}}\,,
\ee
where $B$ is the stability bound in \req{B} and $\cbeta$ is the
$L^1$-norm of the Mayer $f$-function
\[
   f(x) \,=\, e^{-\beta u(x)}-1\,, \qquad x\in\R^d\,,
\]
i.e., 
\be{cbeta}
   \cbeta \,=\, \int_{\R^d} \bigl| f(x) \bigr|\dx\,.
\ee

For such a Gibbs process there exists a sequence of bounded nonnegative 
distribution functions $\rho^{(m)}$, $m\in\N$: loosely speaking,
$\rho^{(m)}(x_1,\dots,x_m)$ provides the likelihood that any realization of the 
given ensemble contains $m$ particles sitting in $x_1$ through $x_m$ in $\R^d$.
Accordingly, these distribution functions are invariant under permutations
of their arguments.
Furthermore, since the pair potential only 
depends on the relative position of the interacting particles 
the distribution functions are translation 
invariant; in particular, $\rho^{(1)}$ is constant and coincides with the
density $\rho$, and for the pair distribution function we can fix 
$x_2=0$ and consider $\rho^{(2)}$ throughout
to be a function of the remaining variable $x_1\in\R^d$ only.
Since we take $u$ to be even, this property is also inherited by $\rho^{(2)}$.
We mention that if $u$ is also radially symmetric then so is $\rho^{(2)}$,
and then the radial distribution function $g:\R^+\to\R_0^+$ considered by
Henderson is given by
\[
   g(r) \,=\, \frac{\rho^{(2)}(x)}{\rho^2}\,, \qquad |x|=r\,.
\]

Throughout this work we start from
a fixed reference system with a pair potential $\ud\in\ULJ$
at a given inverse temperature $\beta$ and density $\rho_0$ in its gas phase.
Choosing the weight function
\[
   \varrho(x) \,=\, \bigl(1+|x|^2\bigr)^{\alpha/2}\,, \qquad x\in\R^d\,,
\]
in accordance with the parameter $\alpha$ of \req{LJtype}, we define a
Banach space $\V$ of \emph{perturbations} of $u^\dagger$,
namely the set of all functions $v:\R^d\to\R$, for which the associated norm
\[
   \norm{v}_\V \,=\, \max_{x\in\R^d} \bigl|\varrho(x)v(x)\bigr|
\]
is finite. For $\eps>0$ denote by
\[
   u \in \U \,=\, \{u=\ud+v\,:\, \norm{v}_\V < \eps\}
\]
the $\eps$-neigborhood of the reference potential $\ud$ and by
$\overline\U$ its closure (w.r.t.\ the topology of $\V$). 
Then, as shown in \cite{FrHa22}, $\overline\U\subset\ULJ$ for $\eps$
sufficiently small, i.e., the inequalities~\req{LJtype} and \req{z}
-- with $B$ of \req{B} and $c_\beta$ of \req{cbeta} --
remain valid for every $u\in\overline\U$ 
and the corresponding activity $z(u;\rho_0,\beta)$.
Assume for the remainder of this paper that such a value of $\eps>0$ 
has been fixed.
Take note that the Mayer $f$-function associated with any $u\in\U$
belongs to $\V$, and that there are uniform positive bounds from above 
and from below, both for $\cbeta$ and for $\norm{f}_\V$, 
which are valid for all $u\in\U$.

Now we can define the Henderson map $F$ which takes $u\in\dom F=\U$ onto the 
associated molecular pair distribution function $\rho^{(2)}$ 
-- under the given conditions of density and temperature;
since the density is fixed this definition differs from Henderson's original
one by a multiplicative constant only.
It has been shown in \cite{FrHa22} that $F$
is differentiable at every $u\in\U$ with respect to perturbations $v\in\V$,
and its Jacobian $F'(u)$ is mapping $\V$ into $\V$.
While no explicit formula for $F(u)$ is available, 
the Jacobian can be expressed in the form
\be{Fprime}
   -\frac{1}{\beta}\,F'(u) \,=\, M \,+\, T \,+\, K\,,
\ee
compare \cite[Lemma~7.2]{FrHa22}, where
\be{MT}
\begin{aligned}
   (Mv)(x) &\,=\, \rho^{(2)}(x)v(x)\,, \\[1ex]
   (Tv)(x) &\,=\, 2\rho_0\,\omega^{(2)}*v\,(x) \,+\, 
                  \omega^{(2)}*\omega^{(2)}*v\,(x)\,,
\end{aligned}
\ee
and
\be{K}
\begin{aligned}
   (Kv)(x) &\,=\, -\frac{\beta}{2\partial_z\rho}\,
                  \partial_z \omega^{(2)}(x)
                  \int_{\R^d} \partial_z \omega^{(2)}(x')v(x')\dx'\\[1ex]
   &\phantom{\,=\,} \ + 2\int_{\R^d} \omega^{(3)}(x,0,x')v(x')\dx'\\[1ex]
   &\phantom{\,=\,} \ + \frac{1}{2} 
           \int_{\R^d} \int_{\R^d} \omega^{(4)}(x,0,x'',x'+x'')\dx'' v(x')\dx'\,.
\end{aligned}
\ee
Although we have not made this explicit in the notation, all three operators
$M$, $T$, and $K$ depend on $u$, either via the pair distribution function
$\rho^{(2)}$, or via $\omega^{(m)}$, $m=2,3,4$. 
The latter denote the Ursell functions 
associated with $u$, $\rho_0$, and $\beta$: For $m=2$ we have
\be{omega2}
   \omega^{(2)}(x) \,=\, \rho^{(2)}(x)-\rho_0^2\,, \qquad x\in\R^d\,;
\ee
concerning the definition of $\omega^{(m)}$ with $m\geq 3$ we refer to 
Section~\ref{Sec:omega}.

It has further been shown in \cite{FrHa22} that $M$, $T$, and $K$ belong to 
${\cal L}(\V)$ for $u\in\U$ and that they extend by continuity to 
bounded operators in ${\cal L}(L^2(\R^d))$. Moreover, the corresponding
operator $-F'(u)\in{\cal L}(L^2(\R^d))$ is selfadjoint and positive.

\section{Estimates of the Ursell functions}
\label{Sec:omega}
We recall from \cite[Proposition~4.1]{Hank18} that the space $\V$ is closed
with respect to convolution, and that 
\be{PropIBI4.1}
   \norm{v*v'}_{\V} \,\leq\, c_\varrho 2^{\alpha+1}\norm{v}_\V\norm{v'}_\V
\ee
with 
\be{crho}
   c_\varrho \,=\, \norm{1/\varrho}_{L^1(\R^d)}\,.
\ee
Moreover, if $v\in\V$ and $\gamma\geq\norm{v}_{L^1(\R^d)}/q$ for some $0<q<1$ 
then the $n$-fold
autoconvolution $V_n=v*v*\dots*v$ of $v$ satisfies
\be{autoconv}
   \norm{V_n}_\V \,\leq\, C_* \gamma^{n-1} \norm{v}_\V
\ee
for every $n\in\N$ and some constant $C_*>1$, which only depends on 
the choice of $q$, compare \cite[Proposition~4.2]{Hank18}. 
The proof of these results is based on an auxiliary estimate, 
which we will frequently use in the sequel; 
we therefore include this result and its proof for 
the convenience of the reader.

\begin{lemma}
\label{Lem:fundamental}
There holds
\bdm
   \frac{1}{\varrho(x_1-x_3)\varrho(x_2-x_3)}
   \,\leq\, \frac{2^\alpha}{\varrho(x_1-x_2)}
        \Bigl(\frac{1}{\varrho(x_1-x_3)} \,+\, \frac{1}{\varrho(x_2-x_3)}\Bigr)
\edm
for every $x_1,x_2,x_3\in\R^d$.
\end{lemma}

\begin{proof}
We distinguish two cases: For $|x_3-x_2|\geq |x_1-x_2|/2$ we have
\bdm
   \varrho(x_2-x_3) \,\geq\, 2^{-\alpha} \varrho(x_1-x_2)\,,
\edm
whereas for $|x_3-x_2|<|x_1-x_2|/2$ there holds
\bdm
   \varrho(x_1-x_3) \,>\, 2^{-\alpha} \varrho(x_1-x_2)\,.
\edm
Multiplying the first inequality by $\varrho(x_2-x_3)$ and the second by
$\varrho(x_1-x_3)$ and combining the two inequalities we obtain the desired 
estimate.
\end{proof}

Let us come back to the reference system specified in Section~\ref{Sec:Setting}
with a pair potential $\ud\in\ULJ$, an inverse temperature $\beta>0$,
and a density $\rho_0$ in the gas phase; furthermore, let $\eps>0$ be chosen
as above, such that $\overline\U\subset\ULJ$ and $z(u;\rho_0,\beta)$
satisfies \req{z} for every $u\in\overline\U$.

The aforementioned Ursell functions $\omega^{(m)}$, $m\geq 3$, associated 
with some $u\in\U$ and activity $z=z(u;\rho_0,\beta)$ can be expressed in terms 
of so-called \emph{cluster expansions} involving the activity and
the corresponding Mayer $f$-function, 
cf., e.g., the appendix of \cite{FrHa22}.\footnote{For $m=2$ this expansion
agrees with our definition~\req{omega2}, if the second variable
is taken to be zero.} 
More specifically,
\be{omega-m}
\begin{aligned}
   &\omega^{(m)}(x_1,\dots,x_m) \\[1ex]
   &\qquad
    \,=\, \sum_{n=m}^\infty \frac{z^n}{(n-m)!}
         \int_{(\R^d)^{n-m}} \sum_{\gC\in \gCC_n} \prod_{(i,j)\in\gC} f(x_i-x_j)
         \dx_{m+1}\cdots\dx_n\,,
\end{aligned}
\ee
where $\gCC_n$ denotes the set of undirected connected graphs with $n$ nodes 
labeled $1,\dots,n$ (and with associated coordinates $x_1,\dots,x_n\in\R^d$,
respectively); the product is taken over all edges of the graph,
where $(i,j)$ is our notation for an edge connecting nodes $i$ and $j$. 
In the term corresponding to $n=m$ the integral has to be 
replaced by the value of its integrand. As is common we color nodes
$1$ through $m$ in white, and the others in black. The coordinates of the
black ones appear as integration variables in the cluster expansion.

The absolute values of the Ursell functions can be estimated using so-called
\emph{tree-graph} inequalities, where the connected graphs are
replaced by trees; the particular tree-graph inequality below is taken from 
Ueltschi~\cite{Uelt17}:
Denoting by $\gTT_n\subset\gCC_n$ the set of trees with nodes $1$ through $n$,
there holds
\be{treegraph}
   \Biggl|\sum_{\gC\in \gCC_n} \prod_{(i,j)\in\gC} f(x_i-x_j)|\Biggr|
   \,\leq\, e^{n\beta B}
            \sum_{\gT\in\gTT_n}
               \prod_{(i,j)\in\gT} \bigl|f(x_i-x_j)\bigr|\,,
\ee
where $B$ is the stability constant in \req{B}.
From this it readily follows that
\be{treegraph-Ursell}
\begin{aligned}
   &\bigl|\omega^{(m)}(x_1,\dots,x_m)\bigr|\\[1ex]
   &\qquad
    \,\leq\, \sum_{n=m}^\infty \frac{(ze^{\beta B})^n}{(n-m)!} 
            \sum_{\gT\in\gTT_n}
            \int_{(\R^d)^{n-m}} \prod_{(i,j)\in\gT} \bigl|f(x_i-x_j)\bigr|
            \dx_{m+1}\cdots\dx_n\,.
\end{aligned}
\ee
Again, the integral for $n=m$ has to be replaced by the value of its integrand.

In \cite{Groe67} Groeneveld conjectured that $\omega^{(2)}$ belongs to $\V$.
This was finally proved in \cite{DRS20,Hank18} with a bound 
for $\norm{\omega^{(2)}}_\V$ which is uniform for all $u\in\U$ and the
associated value $z=z(u;\rho_0,\beta)$ of the activity.

Concerning estimates of Ursell functions for arbitrary order wer refer to
\cite{BGM84,DRS20,DuSo76}; 
integrals of $\omega^{(m)}$ had previously been investigated in \cite{Ruel69}.
In the sequel we derive upper bounds for $\omega^{(3)}$ and $\omega^{(4)}$
of a form, first stated by Dorlas, Rebenko, and Savoie in \cite{DRS20}.

\begin{theorem}
\label{Thm:omega3}
There exists a constant $C_3>0$, such that
\be{omega3bd}
   \bigl|\omega^{(3)}(x_1,x_2,x_3)\bigr|
   \,\leq\, C_3\sum_{i=1}^3 \prod_{j\neq i} \frac{1}{\varrho(x_i-x_j)}
\ee
for every $u\in\U$ and associated $z=z(u;\rho_0,\beta)$,
and all $x_1,x_2,x_3\in\R^d$.
\end{theorem}

\begin{proof}
Let $n\geq 4$ and $\gT\in\gTT_n$ be arbitrary but fixed, and consider 
the integral
\be{tree3integral}
   J \,=\, \int_{(\R^d)^{n-3}} \prod_{(i,j)\in\gT} \bigl|f(x_i-x_j)\bigr|
   \dx_4\cdots\dx_n
\ee
occurring in \req{treegraph-Ursell}. For any black leaf of this tree
(i.e., any node of degree one with label $k\geq 4$) the corresponding integral 
over $x_k\in\R^d$ in \req{tree3integral} can be evaluated. The result $\cbeta$
is being multiplied by an integral over the remaining variables; 
this integral is similar to $J$, with an associated tree which is obtained 
when eliminating node $k$ and its connecting edge from $\gT$. 
Inductively we can proceed to reduce this tree 
(black) leaf by leaf, until we arrive at the \emph{backbone} $\gB$ of $\gT$, 
i.e., the subtree of $\gT$ which only consists of those nodes of $\gT$, 
which are required to connect the white nodes $1$, $2$, and $3$. 
If $p$ is the corresponding number of nodes in $\gB$, it follows that
\be{tree3integralprime}
   J \,=\,\cbeta^{n-p}
          \int_{(\R^d)^{p-3}} \prod_{(i,j)\in\gB} \bigl|f(x_i-x_j)\bigr|
          \dx_4\cdots\dx_p\,,
\ee
where we have assumed without loss of generality
that the remaining nodes are the ones with labels $1$ through $p$.

We call a node with degree three or higher a \emph{junction} of the tree;
for the backbone $\gB$ of $\gT$ the number $q$ of junctions is either zero 
or one. The nodes $1$, $2$, $3$, and the possible junction at node $4$, 
say, are connected by individual \emph{chains} of black nodes (a chain can
consist of a single edge only). 
If nodes $k+1$ through $l-1$ are the inner nodes of
such a chain, connecting (in this order) two nodes associated with 
coordinates $x$ and $y$, then the corresponding integrals are given by the 
autoconvolution product $V_{l-k}$ of $v=|f|$, i.e., 
\bdm
   \int_{(\R^d)^{l-k-1}} 
      \bigl|f(x_{k+1}-x)f(x_{k+2}-x_{k+1})\cdots f(y-x_{l-1})\bigr|
   \dx_{k+1}\cdots\dx_{l-1}
   \,=\, V_{l-k}(y-x)\,.
\edm
Let
\[
   \gamma \,=\, \Bigl(\frac{\cbeta}{z_0}\,e^{-\beta B-1}\Bigr)^{1/2}
\]
with $z_0$ of \req{z}, so that
\be{q}
   q \,:=\, \gamma z_0 e^{\beta B+1} 
     \,=\, \bigl(\cbeta z_0 e^{\beta B+1}\bigr)^{1/2}
     \,=\, e^{-\beta B/2} \,<\, 1
\ee 
and
\[
   \gamma \,=\, c_\beta / q \,=\, \norm{f}_{L^1(\R^d)}/q\,.
\]
Then it follows from \req{autoconv} that
\bdm
   V_{l-k}(y-x) \,\leq\, \norm{V_{l-k}}_\V \frac{1}{\varrho(y-x)}
               \,\leq\, C_* \gamma^{l-k-1} \norm{f}_\V \frac{1}{\varrho(y-x)}\,,
\edm
where $C_*>1$ only depends on this choice of $q$, 
but is independent of the length of the chain. 
If the chain consists of a single edge with no inner nodes 
then the corresponding product is the single factor 
\bdm
   \bigl|f(y-x)\bigr| \,\leq\, \norm{f}_\V \frac{1}{\varrho(y-x)}
   \,\leq\, C_*\norm{f}_\V \frac{1}{\varrho(y-x)}\,.
\edm


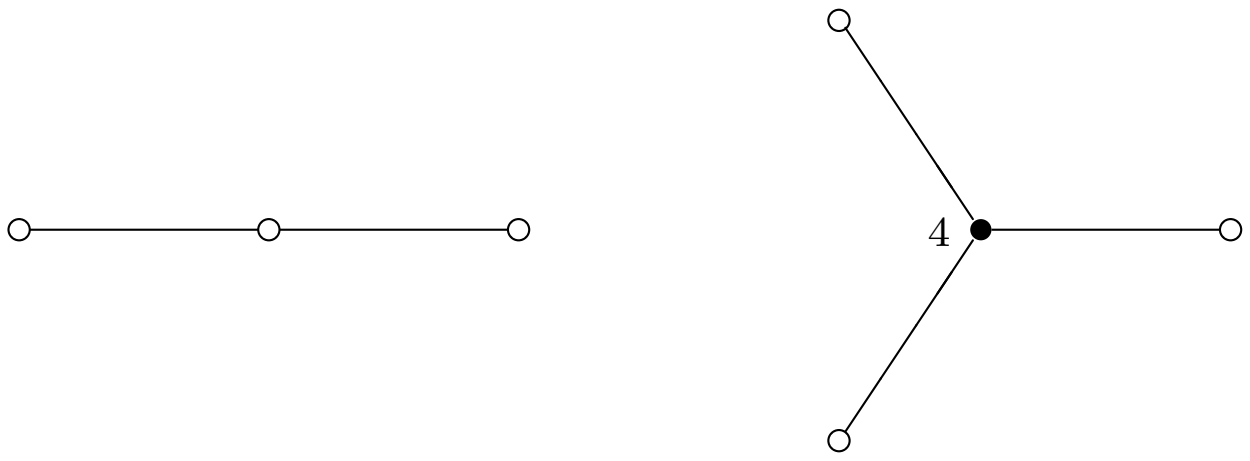
\begin{figure}
\centerline{
\begin{minipage}[t]{8cm}
\begin{picture}(228,84)
\put(0,40){\circle{4}}
\put(2,40){\line(1,0){43}}
\put(47,40){\circle{4}}
\put(49,40){\line(1,0){43}}
\put(94,40){\circle{4}}
\put(154.3,0.3){\circle{4}}
\put(154.3,79.4){\circle{4}}
\put(155.5,2){\line(2,3){24}}
\put(155.5,78){\line(2,-3){24}}
\put(181,40){\circle*{4}}
\put(171,37){\text{\footnotesize$4$}}
\put(183,40){\line(1,0){43}}
\put(228,40){\circle{4}}
\end{picture}
\end{minipage}}
\caption{All possible reduced trees $\gR$ which occur in the proof of
Theorem~\ref{Thm:omega3}. Nodes $1$, $2$, and $3$ are shown in white.}
\label{Fig1}
\end{figure}

In this way we can eliminate the integrals in \req{tree3integralprime} 
over all the inner nodes of the aforementioned chains in $\gB$ 
to obtain an upper bound for $J$. Concerning the underlying graph $\gB$ 
this corresponds to replacing each of these chains by a single edge, 
which leads to one of the reduced trees $\gR$ shown in Figure~\ref{Fig1}. 
The resulting inequality reads
\begin{subequations}
\label{eq:J3bounds}
\be{J3bounds-a}
   J \,\leq\, C_*^2 \gamma^{n-3} \norm{f}_\V^2 \!\!
              \prod_{(i,j)\in\gR} \frac{1}{\varrho(x_i-x_j)}
     \,=\, \frac{C_*^2\norm{f}_\V^2q^3}{\cbeta^3}\,\gamma^n\!\!
              \prod_{(i,j)\in\gR} \frac{1}{\varrho(x_i-x_j)}\,,
\ee
when $\gR$ is a chain, and
\be{J3bounds-b}
\begin{aligned}
   J &\,\leq\, C_*^3 \gamma^{n-4} \norm{f}_\V^3 
               \int_{\R^d} \prod_{i=1}^3 \frac{1}{\varrho(x_i-x_4)} \dx_4\\[1ex]
     &\,=\, \frac{C_*^3\norm{f}_\V^3q^4}{\cbeta^4}\,\gamma^n 
               \int_{\R^d} \prod_{i=1}^3 \frac{1}{\varrho(x_i-x_4)}
               \dx_4\,,
\end{aligned}
\ee
\end{subequations}
respectively, if $\gR$ is the star shown in Figure~\ref{Fig1}.
Since $\norm{f}_\V$ is uniformly bounded and $\cbeta$ is bounded away from zero
for $u\in\U$,
the two fractions in front of the integrals in \req{J3bounds} can be replaced
by a common constant, which is independent of $u\in\U$
and the particular tree $\gT\in\gTT_n$, $n\geq 4$.

The case~\req{J3bounds-b} requires another nontrivial estimate to get rid of 
the remaining integral. For this we utilize Lemma~\ref{Lem:fundamental} 
-- with $x_3$ replaced by $x_4$ -- and obtain
\bdmal
   \int_{\R^d}\prod_{i=1}^3 \frac{1}{\varrho(x_i-x_4)}\dx_4
   \,\leq &\ \frac{2^\alpha}{\varrho(x_1-x_2)}
             \int_{\R^d} \frac{1}{\varrho(x_1-x_4)}\frac{1}{\varrho(x_3-x_4)}\dx_4
             \\[1ex]
            &\quad +\, 
             \frac{2^\alpha}{\varrho(x_1-x_2)}
             \int_{\R^d} \frac{1}{\varrho(x_2-x_4)}\frac{1}{\varrho(x_3-x_4)}\dx_4
             \\[1ex]
   \,\leq &\ c_\varrho 2^{2\alpha+1} 
             \left( \frac{1}{\varrho(x_1-x_2)\varrho(x_1-x_3)}
                    \,+\, \frac{1}{\varrho(x_1-x_2)\varrho(x_2-x_3)}\right),
\edmal
the second estimate following from \req{PropIBI4.1}.

We therefore conclude from \req{J3bounds} the inequality
\be{J3finalbound}
   J \,\leq\, C\gamma^n \sum_{i=1}^3 \prod_{j\neq i} \frac{1}{\varrho(x_j-x_i)}
\ee
with a uniform constant $C>0$,
valid for every $u\in\U$ and every particular tree
$\gT\in\gTT_n$, $n\geq 4$; 
moreover, \req{J3finalbound} is trivially correct also for all the
three trees $\gT\in\gTT_3$ with an appropriate adjustment of $C$.
Inserting this estimate into \req{treegraph-Ursell}, 
using the cardinality $n^{n-2}$ of $\gTT_n$ and the definition~\req{q} of $q$, 
this yields
\bdmal
   \bigl|\omega^{(3)}(x_1,x_2,x_3)\bigr|
   &\,\leq\, C \left(
                  \sum_{n=3}^\infty 
                     (\gamma ze^{\beta B})^n \frac{n^{n-2}}{(n-3)!}
               \right)
             \sum_{i=1}^3 \prod_{j\neq i} \frac{1}{\varrho(x_j-x_i)}\\[1ex]
   &\,\leq\, C \left(
                  \sum_{n=3}^\infty 
                     (\gamma z_0e^{\beta B})^n e^n (n-2)
               \right)
             \sum_{i=1}^3 \prod_{j\neq i} \frac{1}{\varrho(x_j-x_i)}\\[1ex]
   &\,=\, \frac{Cq^3}{(1-q)^2}\,
             \sum_{i=1}^3 \prod_{j\neq i} \frac{1}{\varrho(x_j-x_i)}\,,
\edmal
which provides the desired bound.
\end{proof}

Next we turn to derive an analogous bound for $\omega^{(4)}$.

\begin{theorem}
\label{Thm:omega4}
There exists a constant $C_4>0$, such that
\be{omega4bd}
   \bigl|\omega^{(4)}(x_1,x_2,x_3,x_4)\bigr|
   \,\leq\, C_4\sum_{\gT'\in\gTT_4} \prod_{(i,j)\in\gT'} \frac{1}{\varrho(x_i-x_j)}
\ee
for every $u\in\U$ and associated $z=z(u;\rho_0,\beta)$, 
and all $x_1,\dots,x_4\in\R^d$.
\end{theorem}

\begin{proof}
The proof follows the same line of argument as the proof of 
Theorem~\ref{Thm:omega4}. For a fixed tree $\gT\in\gTT_n$ with $n\geq 4$ we
consider the integral
\[
   J \,=\, \int_{(\R^d)^{n-4}} \prod_{(i,j)\in\gT} \bigl|f(x_i-x_j)\bigr|
   \dx_5\cdots\dx_n\,.
\]
We eliminate successively the black leaves of $\gT$ to reduce this graph to 
its backbone $\gB$ which only consists of nodes $1$ through $4$ and
the necessary black nodes to connect them. Here the backbone can have 
$\nu=0$, $1$, or $2$ black junctions. 
Then we replace the connecting chains by edges to obtain the tree $\gR$, 
which consists of the four nodes $1$ through $4$ and the $\nu$ 
black junctions. If $\nu=0$ then $\gR\in\gTT_4$, and the corresponding 
upper bound of $J$ is
\begin{subequations}
\label{eq:J4bounds}
\be{J4bounds-a}
   J \,\leq\, C_*^3\gamma^{n-4}\norm{f}_\V^3\!\!
              \prod_{(i,j)\in\gR} \frac{1}{\varrho(x_i-x_j)}
     \,=\, \frac{C_*^3\norm{f}_\V^3q^4}{\cbeta^4}\,
              \gamma^n\!\!\prod_{(i,j)\in\gR} \frac{1}{\varrho(x_i-x_j)}\,,
\ee
where $C_*$, $\gamma$, and $q$ are the same as in the proof of
Theorem~\ref{Thm:omega3}.


\begin{figure}
\centerline{
\begin{minipage}[t]{10.4cm}
\begin{picture}(295,104)
\put(10,20){\circle{4}}
\put(0,17){\text{\footnotesize$2$}}
\put(10,100){\circle{4}}
\put(0,98){\text{\footnotesize$1$}}
\put(10.5,22){\line(1,2){18}}
\put(10.5,98){\line(1,-2){18}}
\put(30,60){\circle*{4}}
\put(20,57){\text{\footnotesize$5$}}
\put(31,60){\line(1,0){27}}
\put(60,60){\circle{4}}
\put(58,49){\text{\footnotesize$3$}}
\put(62,60){\line(1,0){26}}
\put(90,60){\circle{4}}
\put(88,49){\text{\footnotesize$4$}}
\put(45,0){\text{\footnotesize$\gR_1$}}
\put(124.3,20.3){\circle{4}}
\put(114,17){\text{\footnotesize$2$}}
\put(124.3,99.4){\circle{4}}
\put(114,97.4){\text{\footnotesize$1$}}
\put(125.5,22){\line(2,3){24}}
\put(125.5,98){\line(2,-3){24}}
\put(151,60){\circle*{4}}
\put(141,57){\text{\footnotesize$5$}}
\put(176.5,22){\line(-2,3){24}}
\put(177.8,99.4){\circle{4}}
\put(182.8,17){\text{\footnotesize$4$}}
\put(176.5,98){\line(-2,-3){24}}
\put(177.8,20.3){\circle{4}}
\put(182.8,97.4){\text{\footnotesize$3$}}
\put(146,0){\text{\footnotesize$\gR_2$}}
\put(220,20){\circle{4}}
\put(210,17){\text{\footnotesize$2$}}
\put(220,100){\circle{4}}
\put(210,98){\text{\footnotesize$1$}}
\put(220.5,22){\line(1,2){18}}
\put(220.5,98){\line(1,-2){18}}
\put(240,60){\circle*{4}}
\put(230,57){\text{\footnotesize$5$}}
\put(241,60){\line(1,0){27}}
\put(270,60){\circle*{4}}
\put(275,57){\text{\footnotesize$6$}}
\put(290,20){\circle{4}}
\put(290,100){\circle{4}}
\put(289.5,22){\line(-1,2){18}}
\put(295,17){\text{\footnotesize$4$}}
\put(289.5,98){\line(-1,-2){18}}
\put(295,98){\text{\footnotesize$3$}}
\put(250,0){\text{\footnotesize$\gR_3$}}
\end{picture}
\end{minipage}}
\caption{The reduced trees with one or two junctions
which occur in the proof of Theorem~\ref{Thm:omega4}.}
\label{Fig2}
\end{figure}
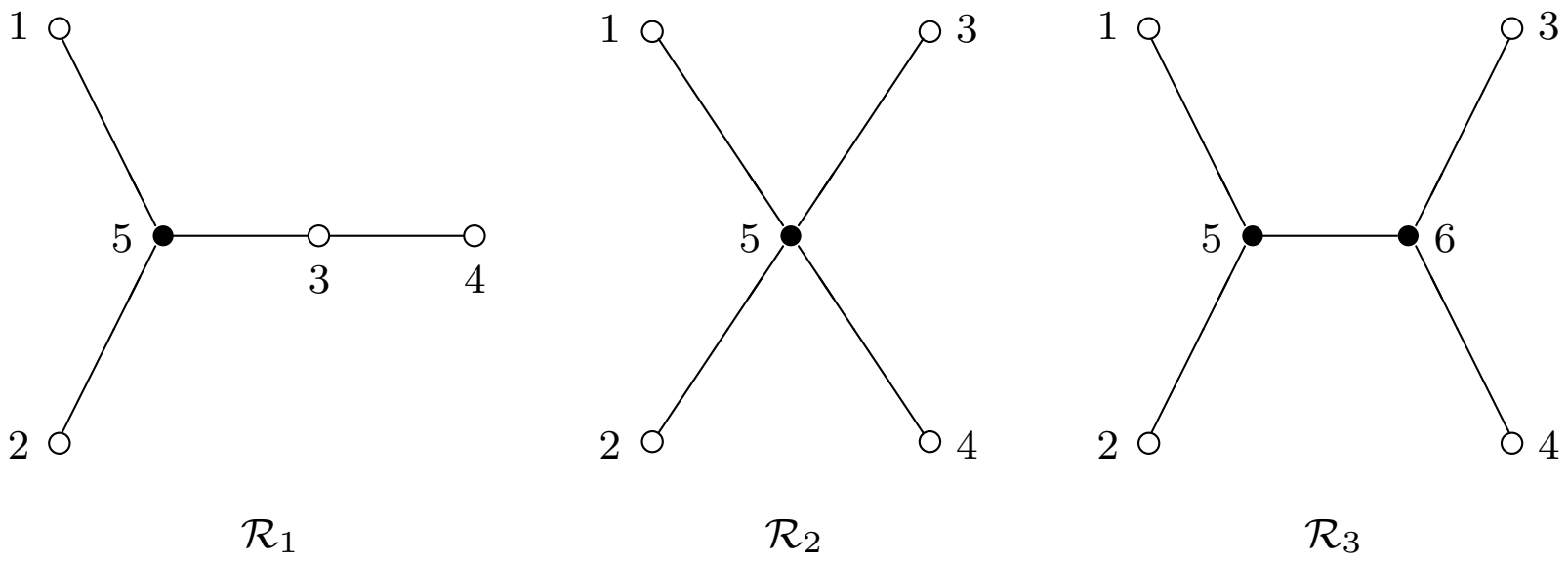

If $\nu>0$ then the reduced tree is one of the three trees displayed
in Figure~\ref{Fig2} -- up to permutations of the white nodes.
The tree $\gR_1$ in this figure can be obtained from the star in 
Figure~\ref{Fig1} by adding an additional (white) node and a
connecting edge to node 3 (and renumbering nodes $4$ and $5$). Similar to
\req{J3bounds-b} we thus conclude that
\bdm
   J \,\leq\, C_*^4 \gamma^{n-5} \norm{f}_\V^4 \frac{1}{\varrho(x_3-x_4)}
              \int_{\R^d} \prod_{i=1}^3 \frac{1}{\varrho(x_i-x_5)}\dx_5\,,
\edm
and as in the proof of Theorem~\ref{Thm:omega3} this yields
\be{J4bounds-b}
   J \,\leq\, \frac{C_*^4\norm{f}_\V^4q^5}{\cbeta^5}\,
              \gamma^n\,\frac{1}{\varrho(x_3-x_4)}
              \frac{c_\varrho 2^{2\alpha+1}}{\varrho(x_1-x_2)}
              \Bigl(\frac{1}{\varrho(x_1-x_3)}+\frac{1}{\varrho(x_2-x_3)}\Bigr)
              \,.
\ee
The other two trees $\gR_2$ and $\gR_3$ in Figure~\ref{Fig2} 
can be treated with the help of Lemma~\ref{Lem:fundamental} -- applied to 
nodes $1$, $2$, and $5$, and to nodes $3$, $4$, and $5$ (resp.\ $6$), 
simultaneously: for the star $\gR_2$ with one junction in node $5$
this leads to the bound 
\begin{align}
\nonumber
   J &\,\leq\, C_*^4 \gamma^{n-5} \norm{f}_\V^4 
               \frac{2^{2\alpha}}{\varrho(x_1-x_2)\varrho(x_3-x_4)}
               \sum_{i=1}^2\sum_{j=3}^4 
                  \int_{\R^d} \frac{1}{\varrho(x_i-x_5)\varrho(x_j-x_5)}\dx_5
               \\[1ex]
\label{eq:J4bounds-c}
     &\,\leq\, \frac{C_*^4\norm{f}_\V^4 c_\varrho 2^{3\alpha+1}q^5}{\cbeta^5}\,
               \gamma^n
               \sum_{i=1}^2\sum_{j=3}^4
                  \frac{1}{\varrho(x_1-x_2)\varrho(x_3-x_4)\varrho(x_i-x_j)}\,,
\end{align}
while for $\gR_3$ we obtain
\begin{align}
\nonumber
   J &\,\leq\, C_*^5 \gamma^{n-6} \norm{f}_\V^5 
               \frac{2^{2\alpha}}{\varrho(x_1-x_2)\varrho(x_3-x_4)} \\[1ex]
\nonumber
     &\qquad   \sum_{i=1}^2\sum_{j=3}^4 
                  \int_{\R^d}\int_{\R^d} 
                     \frac{1}{\varrho(x_i-x_5)\varrho(x_5-x_6)\varrho(x_j-x_6)}
                  \dx_5\dx_6
               \\[1ex]
\label{eq:J4bounds-d}
     &\,\leq\, \frac{C_*^5\norm{f}_\V^5c_\varrho^2 2^{4\alpha+2}q^6}{\cbeta^6}\,
               \gamma^n
               \sum_{i=1}^2\sum_{j=3}^4
                  \frac{1}{\varrho(x_1-x_2)\varrho(x_3-x_4)\varrho(x_i-x_j)}\,.
\end{align}
\end{subequations}
Note that we have used \req{PropIBI4.1} for the final estimates 
in \req{J4bounds-c} and \req{J4bounds-d}. One can easily convince oneself 
that all the products appearing in \req{J4bounds-b} through \req{J4bounds-d} 
are of the form
\bdm
   \prod_{(i,j)\in\gK} \frac{1}{\varrho(x_i-x_j)}\,,
\edm 
where $\gK\in\gTT_4$ is a chain, and in each of these bounds the
corresponding chains are mutually different. 
We therefore find a common constant $C$, such that 
\be{J4finalbound}
   J \,\leq\, C\gamma^n 
              \sum_{\gT'\in\gTT_4} \prod_{(i,j)\in\gT'} \frac{1}{\varrho(x_j-x_i)}
\ee
for every $u\in\U$, every tree $\gT\in\gTT_n$, and every $n\geq 4$.
Inserting \req{J4finalbound} into \req{treegraph-Ursell} we finally arrive at
the desired upper bound for $\omega^{(4)}$:
\bdmal
   \bigl|\omega^{(4)}(x_1,x_2,x_3,x_4)\bigr|
   &\,\leq\, C \left(
                  \sum_{n=4}^\infty 
                     (\gamma ze^{\beta B})^n \frac{n^{n-2}}{(n-4)!}
               \right)
             \sum_{\gT'\in\gTT_4}\prod_{(i,j)\in\gT'}
                \frac{1}{\varrho(x_j-x_i)}\\[1ex]
   &\,\leq\, \frac{2Cq^4}{(1-q)^3}\,
             \sum_{\gT'\in\gTT_4}\prod_{(i,j)\in\gT'} \frac{1}{\varrho(x_j-x_i)}
\edmal
because $\gamma z_0 e^{\beta B+1}=q<1$ according to \req{q}.
\end{proof}

\begin{remark}
\label{Rem:Dorlas}
\rm
We mention that Dorlas, Rebenko, and Savoie~\cite{DRS20} analyzed 
the statistics of much more general particle configurations. 
As a corollary they deduced bounds for $\omega^{(3)}$ and $\omega^{(4)}$ which
look like the ones above, but are valid for a somewhat smaller range 
of activities only. Theorems~\ref{Thm:omega3} and \ref{Thm:omega4} apply
to the full interval \req{z} of activities associated with the gas phase,
in which case the constants $C_3$ and $C_4$ in \req{omega3bd} and \req{omega4bd}
depend on the corresponding value of $z$, of course.
\fin
\end{remark}

\section{The range of \boldmath{$K$}}
\label{Sec:range}
In \cite{FrHa22} we have shown that the operator $K$ of \req{K} can be 
written as a first-kind Fredholm integral operator with a square integrable
kernel function defined in $\R^d\times\R^d$, and hence, $K$ extends 
to a compact operator in ${\cal L}(L^2(\R^d))$.
We will now use the results of the previous section
to establish that the range of this extension belongs to $\V$
and that  $K\in{\cal L}(L^2(\R^d),\V)$. 

\begin{theorem}
\label{Thm:K}
Let $u\in\U$ and $z=z(u;\rho_0,\beta)$ be the associated activity of the
Gibbs ensemble for the given conditions of density and temperature in the
gas phase. 
Then the integral operator $K$ of \req{K} belongs to ${\cal L}(L^2(\R^d),\V)$ 
and is uniformly bounded in this space for $u\in\U$.
\end{theorem}

\begin{proof}
To prove this result we will investigate the three operators $K_1$, $K_2$,
and $K_3$ corresponding to the three lines of \req{K} individually.
As shown in the proof of Theorem 8.1 of \cite{FrHa22}, 
$\partial_z\omega^{(2)}$ belongs to $\V$, 
hence the rank one operator $K_1$ in the first line of \req{K} is readily seen 
to belong to ${\cal L}(L^2(\R^d),\V)$. Since $\norm{\partial_z\omega^{(2)}}_\V$
is uniformly bounded for $u\in\U$, 
the same is true for the corresponding operator norm of $K_1$.

Concerning $K_2$ we conclude from Theorem~\ref{Thm:omega3} that
\bdmal
   \bigl|(K_2v)(x)\bigr| 
   &\,\leq\, \frac{2C_3}{\varrho(x)} 
             \left(\int_{\R^d}\frac{1}{\varrho(x-x')}\,\bigl|v(x')\bigr|\dx'
                   \,+\, \int_{\R^d}\frac{1}{\varrho(x')}\,\bigl|v(x')\bigr|\dx'
             \right)\\[1ex]
   &\phantom{\,\leq\ }
             \,+\, 2C_3\int_{\R^d}
                          \frac{1}{\varrho(x-x')\varrho(x')}\,\bigl|v(x')\bigr|
                       \dx'\,.
\edmal
Using Lemma~\ref{Lem:fundamental} for the term in the second line we arrive at
\bdm
   \bigl|(K_2v)(x)\bigr|
   \,\leq\, \frac{2C_3(1+2^\alpha)}{\varrho(x)}
             \left(\int_{\R^d}\frac{1}{\varrho(x-x')}\,\bigl|v(x')\bigr|\dx'
                   \,+\, \int_{\R^d}\frac{1}{\varrho(x')}\,\bigl|v(x')\bigr|\dx'
             \right)\,.
\edm
The continuity of $K_2:L^2(\R^d)\to\V$ thus follows from the Cauchy-Schwarz
inequality, and the resulting upper bound for its norm is independent
of $u\in\U$.


The operator $K_3$ requires more work and a detailed study of the 16 trees
in $\gTT_4$.
We start with the four trees in the set $\gTT_{4a}$,
which share the edges $(1,2)$ and $(3,4)$, and let
\bdm
   \varphi^{(4)}_a(x_1,x_2,x_3,x_4)
   \,=\, \sum_{\gT'\in\gTT_{4a}} \prod_{(i,j)\in\gT'}\frac{1}{\rho(x_i-x_j)}\,.
\edm
Then
\begin{subequations}
\label{eq:phi4}
\be{phi4a}
   \int_{\R^d} \varphi^{(4)}_a(x,0,x'',x'+x'') \dx''
   \,=\, \frac{4}{\varrho(x)\varrho(x')}\int_{\R^d}\frac{1}{\varrho(x'')}\dx''
   \,=\, \frac{4c_\varrho}{\varrho(x)\varrho(x')}\,.
\ee
In $\gTT_{4b}$ we gather the remaining four trees of $\gTT_4$, which share
the edge $(1,2)$. For those trees we let
\bdm
   \varphi^{(4)}_b(x_1,x_2,x_3,x_4)
   \,=\, \sum_{\gT'\in\gTT_{4b}} \prod_{(i,j)\in\gT'}\frac{1}{\rho(x_i-x_j)}
\edm
and obtain
\be{phi4b}
\begin{aligned}
   &\int_{\R^d} \varphi^{(4)}_b(x,0,x'',x'+x'') \dx'' \\[1ex]
   &\qquad
    \,=\, \frac{1}{\varrho(x)}
         \Bigl(\frac{1}{\varrho}*\frac{1}{\varrho}(x+x')
               \,+\, \frac{1}{\varrho}*\frac{1}{\varrho}(x-x')
               \,+\, \frac{2}{\varrho}*\frac{1}{\varrho}(x') \Bigr)\\[1ex]
   &\qquad
    \,\leq\,\frac{c_\varrho 2^{\alpha+1}}{\varrho(x)}
         \Bigl(\frac{1}{\varrho(x+x')}\,+\,\frac{1}{\varrho(x-x')}
               \,+\, \frac{2}{\varrho(x')}\Bigr)\,,
\end{aligned}
\ee
where we have used \req{PropIBI4.1} to derive the final bound.
Four of the remaining trees of $\gTT_4$ share the edge $(3,4)$. Those form
the set $\gTT_{4c}$, and for
\bdm
   \varphi^{(4)}_c(x_1,x_2,x_3,x_4)
   \,=\, \sum_{\gT'\in\gTT_{4c}} \prod_{(i,j)\in\gT'}\frac{1}{\rho(x_i-x_j)}
\edm
we find the upper bound
\bdmal
   \int_{\R^d} \varphi^{(4)}_c(x,0,x'',x'+x'') \dx'' 
   &\,=\, \frac{1}{\varrho(x')}
         \Bigl(\frac{1}{\varrho}*\frac{1}{\varrho}(x+x')
               \,+\, \frac{1}{\varrho}*\frac{1}{\varrho}(x-x')
               \,+\, \frac{2}{\varrho}*\frac{1}{\varrho}(x) \Bigr)\\[1ex]
   &\,\leq\,\frac{c_\varrho 2^{\alpha+1}}{\varrho(x')}
         \Bigl(\frac{1}{\varrho(x+x')}\,+\,\frac{1}{\varrho(x-x')}
               \,+\, \frac{2}{\varrho(x)}\Bigr)\,.
\edmal
With the help of Lemma~\ref{Lem:fundamental} this yields the inequality
\be{phi4c}
   \int_{\R^d} \varphi^{(4)}_c(x,0,x'',x'+x'') \dx'' 
   \,\leq\, \frac{c_\varrho 2^{2\alpha+1}}{\varrho(x)}
            \Bigl(\frac{1}{\varrho(x+x')}\,+\,\frac{1}{\varrho(x-x')}
                  \,+\, \frac{3}{\varrho(x')}\Bigr)\,.
\ee
Finally, let $\gTT_{4d}$ consist of the last four trees of $\gTT_4$ and 
define $\varphi^{(4)}_d$ accordingly. The corresponding integral is given by
\bdmal
   &\int_{\R^d} \varphi^{(4)}_d(x,0,x'',x'+x'') \dx'' 
    \,=\, \int_{\R^d}
             \frac{1}{\varrho(x''-x)\varrho(x''+x')\varrho(x''+x'-x)} \dx''
          \\[1ex]
   &\qquad
          \,+\,
          \int_{\R^d}\frac{1}{\varrho(x''-x)\varrho(x'')\varrho(x''+x')} \dx''
          \,+\,
          \int_{\R^d}
             \frac{1}{\varrho(x''+x'-x)\varrho(x'')\varrho(x''+x')} \dx''
          \\[1ex]
   &\qquad
          \,+\,
          \int_{\R^d}
             \frac{1}{\varrho(x''+x'-x)\varrho(x''-x)\varrho(x'')} \dx''
          \,.
\edmal
By means of Lemma~\ref{Lem:fundamental} each integral on the right-hand side 
can be bounded by a multiple of $1/\varrho(x)$:
Together with \req{PropIBI4.1} this yields
\be{phi4d}
\begin{aligned}
   &\int_{\R^d} \varphi^{(4)}_d(x,0,x'',x'+x'') \dx'' \\[1ex]
   &\qquad
    \,\leq\, \frac{2^\alpha}{\varrho(x)}
         \Bigl(2\,\frac{1}{\varrho}*\frac{1}{\varrho}(x+x')
               \,+\, 4\,\frac{1}{\varrho}*\frac{1}{\varrho}(x')
               \,+\, 2\,\frac{1}{\varrho}*\frac{1}{\varrho}(x-x') \Bigr)\\[1ex]
   &\qquad
    \,\leq\,\frac{c_\varrho 2^{2\alpha+2}}{\varrho(x)}
         \Bigl(\frac{1}{\varrho(x+x')}\,+\,\frac{2}{\varrho(x')}
               \,+\, \frac{1}{\varrho(x-x')}\Bigr)\,.
\end{aligned}
\ee
\end{subequations}

Now Theorem~\ref{Thm:omega4} implies that
\bdm
   \bigl|\omega^{(4)}\bigr| 
   \,\leq\, C_4\bigl(\varphi^{(4)}_a \,+\, \varphi^{(4)}_b \,+\,
                     \varphi^{(4)}_c \,+\, \varphi^{(4)}_d\bigr)\,,
\edm
and hence, it follows from \req{phi4} that there is some $C>0$, 
independent of $u\in\U$, such that
\bdm
   \int_{\R^d}\bigl|\omega^{(4)} (x,0,x'',x'+x'')\bigr|\dx''
    \,\leq\, \frac{C}{\varrho(x)}
             \Bigl(\frac{1}{\varrho(x+x')}\,+\,\frac{1}{\varrho(x')}
                   \,+\, \frac{1}{\varrho(x-x')}\Bigr)\,.
\edm
Inserting this bound into $K_3$, i.e., the operator defined by
the third line of \req{K}, we conclude with the Cauchy-Schwarz inequality that
\bdm
   \bigl|(K_3v)(x)\bigr|
   \,\leq\, \frac{3C}{2\varrho(x)}\,\norm{1/\varrho}_{L^2(\R^d)}\norm{v}_{L^2(\R^d)}
   \,.
\edm
Accordingly, $K_3\in{\cal L}(L^2(\R^d),\V)$ is uniformly bounded for $u\in\U$.
This concludes the proof.
\end{proof}

For ease of completeness we remark that neither $M$ nor $T$, nor $M+T$ do
map $L^2(\R^d)$ into $\V$. First, if $v\in L^2(\R^d)$ then $Mv$ is unbounded
generically. Second, concerning $Tv$, let
\be{phi}
   \phi \,=\, 2\rho_0\omega^{(2)} \,+\, \omega^{(2)}*\omega^{(2)}\,,
\ee
so that
\[
   Tv \,=\, \phi*v\,,
\]
cf.~\req{MT}; take note that $\phi\in\V\subset L^1(\R^d)$ 
according to \req{PropIBI4.1}. It follows that the Fourier transform
\[
   \widehat{Tv} \,=\, \widehat{\phi}\,\widehat{v}
\]
of $Tv$ is the product of a $C_0$ function and a generic $L^2$ function, 
hence, $\widehat{Tv}$ fails to belong to $C_0$ generically. 
But in this case $Tv$ cannot belong to $\V\subset L^1(\R^d)$. 
And finally, by the Cauchy-Schwarz inequality, $Tv\in L^\infty(\R^d)$ for
every $v\in L^2(\R^d)$, so that $(M+T)v$ is generically unbounded again.

Accordingly, $F'(u)$ does not map $L^2(\R^d)$ into $\V$, either.

\section{The range of \boldmath{$T\!+\!K$}}
\label{Sec:x=0}
For the next result we need a more refined analysis of the first few
molecular distribution functions which reflects their behavior near the origin 
\emph{and} near infinity. To this end we consider a specific pair potential
$u\in\U$ with $\ud\in\ULJ$ and $\eps$ as before, 
some density $\rho$ in the corresponding gas phase, and the associated activity
$z=z(u;\rho,\beta)$. Along with the distribution functions of the corresponding
Gibbs measure we consider the functions
\be{chi3}
   \chi^{(3)}(x_1,x_2,x_3)
   \,=\, \rho^{(3)}(x_1,x_2,x_3)\,-\,\rho\,\rho^{(2)}(x_2-x_3)
\ee
and 
\be{chi4}
   \chi^{(4)}(x_1,x_2,x_3,x_4)
   \,=\, \rho^{(4)}(x_1,x_2,x_3,x_4)\,-\,\rho^{(2)}(x_1-x_2)\rho^{(2)}(x_3-x_4)\,,
\ee
defined in $(\R^d)^3$, respectively $(\R^d)^4$. We also let
\be{eta}
   \eta(x_1,x_2,x_3,x_4)
   \,=\, \chi^{(4)}(x_1,x_2,x_3,x_4) \,-\, \rho\chi^{(3)}(x_1,x_3,x_4)
         \,-\, \rho\chi^{(3)}(x_2,x_3,x_4)\,.
\ee
These functions have originally been introduced in \cite{Hank18b}.

\begin{lemma}
\label{Lem:Hank18b}
Under the assumption~\req{z} the two functions $\chi^{(3)}$ and $\eta$ 
of \req{chi3}, \req{eta}, satisfy the inequalities
\[
   e^{\beta u(x_3)} \bigl|\chi^{(3)}(x_1,0,x_3)\bigr| 
   \,\leq\, C_3'\,\Bigl(\frac{1}{\varrho(x_1)} \,+\, \frac{1}{\varrho(x_1-x_3)}
                 \Bigr)\phantom{xi}
\]
and
\[
\begin{aligned}
   &e^{\beta u(x_3)} \bigl|\eta(x_1,x_1+x_2,x_3,0)\bigr| \,\leq\, 
         C_4'\,\Bigl(\frac{1}{\varrho(x_3-x_1)\varrho(x_1+x_2)}\\[1ex]
   &\qquad  \,+\,\frac{1}{\varrho(x_3-x_1-x_2)\varrho(x_1)}
            \,+\,\frac{1}{\varrho(x_3-x_1)\varrho(x_2)}\\[1ex]
   &\qquad  \,+\,\frac{1}{\varrho(x_3-x_1-x_2)\varrho(x_2)}
            \,+\,\frac{1}{\varrho(x_1)\varrho(x_2)}
            \,+\,\frac{1}{\varrho(x_1+x_2)\varrho(x_2)}\Bigr)
\end{aligned}
\]
for suitable constants $C_3',C_4'>0$ and all $x_1,x_2,x_3\in\R^d$.
\end{lemma}

\begin{proof}
The first assertion is, essentially, proved in Proposition~4.2 of 
\cite{Hank18b}, the second is a partial result from the proof of 
Proposition~4.3 of \cite{Hank18b}, 
provided that the bounded function $G$, which occurs in the 
corresponding statements of \cite{Hank18b} can be chosen to be
\be{Gprime}
   G(x) \,=\, C_G\,\frac{1}{\varrho(x)}\,, \qquad x\in\R^d\,,
\ee
for some suitable constant $C_G$.\footnote{Take note that by dominated 
convergence the integration domain $\Lambda$ in \cite{Hank18b} can be 
replaced by $\R^d$.} 
In the proofs of the aforementioned two statements in \cite{Hank18b} the
only property of $G$ which is used, is that it satisfies the inequality
\be{G}
   \sum_{n=2}^\infty \frac{(ze^{2\beta B})^n}{(n-2)!} \sum_{\gT\in\gTT_n}
     \int_{(\R^d)^{n-2}} \prod_{(i,j)\in\gT} \bigl|f(x_i-x_j)\bigr|\dx_3\cdots\dx_n
   \,\leq\, G(x_1-x_2)
\ee
for any $x_1,x_2\in\R^d$; compare~\cite[Lemma~3.1]{Hank18b}.

To verify that we can choose $G$ as in \req{Gprime} we proceed as 
in the proof of the present Theorem~\ref{Thm:omega3} and reduce the
integral $J_\gT$ in \req{G} over all black nodes of the tree $\gT$ to an 
integral over the black nodes of the backbone $\gB$ of $\gT$, which connects 
the two white nodes 1 and 2;
compare \req{tree3integral}, \req{tree3integralprime}. Since this backbone
is a chain with, say, $p\leq n-2$ black nodes, we obtain the identity
\bdm
   J_\gT \,=\, \int_{(\R^d)^{n-2}} 
                 \prod_{(i,j)\in\gT} \bigl|f(x_i-x_j)\bigr|\dx_3\cdots\dx_n
         \,=\, \cbeta^{n-2-p}\,V_{p+1}(x_1-x_2)\,,
\edm
where $V_{p+1}$ is the $p+1$th autoconvolution product of $v=|f|$, again.
Choosing $\gamma=\cbeta/q$ for any $0<q<1$, it thus follows from
\req{autoconv} that there is some constant $C_*=C_*(q)$, such that
\bdm
   J_\gT \,\leq\, C_*(q) \gamma^{n-2} 
                 \norm{f}_\V\,\frac{1}{\varrho(x_1-x_2)}\,,
\edm
and hence, the left-hand side of \req{G} is bounded by
\bdm
   \sum_{n=2}^\infty \frac{(ze^{2\beta B})^n}{(n-2)!} \sum_{\gT\in\gTT_n} J_\gT
   \,\leq\, \frac{C_*(q)\norm{f}_\V}{\cbeta^2}
            \sum_{n=2}^\infty 
               (z\gamma e^{2\beta B})^n\,\frac{\#\gTT_n}{(n-2)!}
            \frac{1}{\varrho(x_1-x_2)}\,,
\edm
where $\#\gTT_n=n^{n-2}$ denotes the number of trees in $\gTT_n$.
Using that $n^{n-2}/(n-2)!<e^n$, the definition of $\gamma$,
and \req{z}, we therefore conclude that
\bdm
   \sum_{n=2}^\infty \frac{(ze^{2\beta B})^n}{(n-2)!} \sum_{\gT\in\gTT_n} J_\gT
   \,\leq\, \frac{C_*(q)\norm{f}_\V}{\cbeta^2}
            \sum_{n=2}^\infty \Bigl(\frac{z}{qz_0}\Bigr)^n
            \frac{1}{\varrho(x_1-x_2)}\,.
\edm
By fixing $q=(z/z_0)^{1/2}<1$ we now see that the function $G$ defined
in \req{Gprime} with
\bdm
   C_G \,=\, \frac{C_*(q)\norm{f}_\V}{\cbeta^2}\frac{q^2}{1-q}
\edm
does indeed satisfy \req{G}.
\end{proof}
 
Now we introduce the Banach space
\[
   \X \,=\, \bigl\{\, \psi\in L^\infty(\R^d)\,:\, 
                      e^{\beta u}\psi\in L^\infty(\R^d) \,\bigr\}\,,
\]
with the induced norm
\[
  \norm{\psi}_\X \,=\, \sup_{x\in\R^d} e^{\beta u(x)}\bigl|\psi(x)\bigr|\,.
\]
Functions $\psi\in\X$ vanish exponentially fast near the origin due to
the lower bound~\req{LJtype} for the given pair potential. 
As an example we mention that the pair distribution function $\rho^{(2)}$ 
belongs to $\X$, as has been pointed out in \cite[Remark~3.4]{Hank18a}.
Furthermore, it has implicitly been shown in \cite{Hank18} that
$\partial_u\rho^{(2)}\in{\cal L}(\V,\X)$, where $\partial_u\rho^{(2)}$
denotes the partial derivative of $\rho^{(2)}$ with respect to $u$
(with the activity being kept fixed); compare~\cite[(6.7)]{Hank18}.
As we show now, two of the operators in \req{Fprime} which make up $F'(u)$
extend to bounded operators from $L^2(\R^d)$ to $\X$.

\begin{theorem}
\label{Thm:R}
Let $u\in\U$ and $\rho_0$ be the given value of the density in the corresponding
gas phase. Then the operator
\be{R}
   R \,=\, -\frac{1}{\beta}\,F'(u) \,-\, M \,=\, T \,+\, K
\ee
belongs to ${\cal L}(L^2(\R^d),\X)$.
\end{theorem}

\begin{proof}
Consider some fixed $v\in\V$. Then
\bdm
   -\frac{1}{\beta}\, F'(u)v 
   \,=\, -\frac{1}{\beta}\,\partial_u\rho^{(2)}v
         \,-\, \frac{2}{\beta^2z}\,\frac{1}{\partial_z\rho}
               \int_{\R^d}\nabla_u\rho(x')v(x')\dx' \,\nabla_u\rho\,,
\edm
where the second term on the right-hand side stems from the side constraint 
that $\rho=\rho(u,z(u))=\rho_0$; compare the proof of Lemma~7.2 
in \cite{FrHa22}. We further recall from \cite[(5.20)]{FrHa22} that
\be{FrHa22-5.20}
   \nabla_u\rho \,=\, -\frac{\beta z}{2}\,\partial_z\rho^{(2)}\,,
\ee
and use the representation of $\partial_u\rho^{(2)}v$ in \cite[(7.5)]{FrHa22}: 
This yields
\bdmal
   (Rv)(x)
   &\,=\, -\frac{z}{2}\,\frac{1}{\partial_z\rho}
               \int_{\R^d}\partial_z\rho^{(2)}(x')v(x')\dx'\,
               \partial_z\rho^{(2)}(x)
          \,+\, 2\int_{\R^d}\rho^{(3)}(x',0,x)v(x')\dx'\\[1ex]
   &\phantom{\,=\ }
          \,+\, \frac{1}{2}
                \int_{\R^d}v(x')
                   \int_{\R^d}\chi^{(4)}(x'',x''+x',x,0)\dx''\dx'\,,
\edmal
where we have used the function $\chi^{(4)}$ of \req{chi4} and its invariance
under permutations of its first and second pair of arguments. 
With the help of \req{chi3} and \req{eta} we conclude that
\bdmal
   (Rv)(x)
   &\,=\, -\frac{z}{2}\,\frac{1}{\partial_z\rho}
               \int_{\R^d}\partial_z\rho^{(2)}(x')v(x')\dx'\,
               \partial_z\rho^{(2)}(x)
          \,+\, 2\int_{\R^d}\chi^{(3)}(x',0,x)v(x')\dx'\\[1ex]
   &\phantom{\,=\ }
          \,+\, 2\rho_0\,\rho^{(2)}(x)\int_{\R^d}v(x')\dx'
          \,+\, \frac{1}{2}
                \int_{\R^d}v(x')\int_{\R^d}\eta(x'',x''+x',x,0)\dx''\dx'\\[1ex]
   &\phantom{\,=\ }
          \,+\, \frac{\rho_0}{2}
                \int_{\R^d}v(x')
                \Bigl(\int_{\R^d}\chi^{(3)}(x'',x,0)\dx''
                 \,+\,\int_{\R^d}\chi^{(3)}(x''+x',x,0)\dx''\Bigr)\dx'\\[1ex]
   &\,=\, -\frac{z}{2}\,\frac{1}{\partial_z\rho}
               \int_{\R^d}\partial_z\rho^{(2)}(x')v(x')\dx'\,
               \partial_z\rho^{(2)}(x)
          \,+\, 2\int_{\R^d}\chi^{(3)}(x',0,x)v(x')\dx'\\[1ex]
   &\phantom{\,=\ }
          \,+\, 2\rho_0\,\rho^{(2)}(x)\int_{\R^d}v(x')\dx'
          \,+\, \frac{1}{2}
                \int_{\R^d}v(x')\int_{\R^d}\eta(x'',x''+x',x,0)\dx''\dx'\\[1ex]
   &\phantom{\,=\ }
          \,+\, \rho_0 \int_{\R^d}\chi^{(3)}(x'',x,0)\dx''\int_{\R^d}v(x')\dx'\,.
\edmal
Since $\rho^{(3)}$ is bounded, and since
$\chi^{(3)}(\,\cdot\,,x,0)=\chi^{(3)}(\,\cdot\,,0,x)$ as well as 
$\eta(\,\cdot\,,\,\cdot\,+x',x,0)$ are absolutely
integrable according to Lemma~\ref{Lem:Hank18b}, all the above
integrals converge. In view of \req{omega2} we have
\bdm
   \partial_z\rho^{(2)}(x') 
   \,=\, \partial_z\omega^{(2)}(x') \,+\, 2\rho_0\partial_z\rho\,,
\edm
and hence,
\bdmal
   (Rv)(x)
   &\,=\, -\frac{z}{2}\,\frac{1}{\partial_z\rho}
               \int_{\R^d}\partial_z\omega^{(2)}(x')v(x')\dx'\,
               \partial_z\rho^{(2)}(x)
          \,-\, z\rho_0 \int_{\R^d} v(x')\dx'\, \partial_z\rho^{(2)}(x)\\[1ex]
   &\phantom{\,=\ }
          \,+\, 2\int_{\R^d}\!\chi^{(3)}(x',0,x)v(x')\dx'
          \,+\, \frac{1}{2}
                \int_{\R^d}v(x')\int_{\R^d}\eta(x'',x''+x',x,0)\dx''\dx'\\[1ex]
   &\phantom{\,=\ }
          \,+\, 2\rho_0\,\rho^{(2)}(x)\int_{\R^d}v(x')\dx'
          \,+\, \rho_0 \int_{\R^d}\chi^{(3)}(x'',x,0)\dx''\int_{\R^d}v(x')\dx'\,.
\edmal
Now Eqs.~\req{FrHa22-5.20} and \cite[(6.5)]{FrHa22} provide the identity
\be{nabla-u-rho}
\begin{aligned}
   z\,\partial_z\rho^{(2)}(x) 
   &\,=\, -\frac{2}{\beta}\,\nabla_u\rho(x)
    \,=\, 2\,\rho^{(2)}(x) \,+\, \int_{\R^d}\chi^{(3)}(0,x+x'',x'')\dx''\\[1ex]
   &\,=\, 2\,\rho^{(2)}(x) \,+\, \int_{\R^d}\chi^{(3)}(-x'',x,0)\dx''\,,
\end{aligned}
\ee
where we have used the translation invariance of the molecular distribution 
functions in \req{chi3} in the final step. Substituting this last expression 
for $z\partial_z\rho^{(2)}$ in the second term on the right-hand side of our
current representation of $Rv$, we see that all the terms involving the
integral over $v$ cancel, and we are left with
\be{Rv-final}
\begin{aligned}
   &\!\!\!\!(Rv)(x)
    \,=\, -\frac{z}{2}\,\frac{1}{\partial_z\rho}
               \int_{\R^d}\partial_z\omega^{(2)}(x')v(x')\dx'\,
               \partial_z\rho^{(2)}(x)          \\[1ex]
   &\!\!\!\!\quad \,+\, 2\int_{\R^d}\chi^{(3)}(x',0,x)v(x')\dx'
          \,+\, \frac{1}{2}
                \int_{\R^d}v(x')\int_{\R^d}\eta(x'',x''+x',x,0)\dx''\dx'\,.
\end{aligned}
\ee

It remains to show that all three terms on the right-hand side of 
\req{Rv-final}, considered as operators $R_1$, $R_2$, and $R_3$, say,
acting on $v\in\V$, extend to bounded linear operators from $L^2(\R^d)$ to $\X$.
Starting with $R_2$ we readily conclude from Lemma~\ref{Lem:Hank18b}
and the Cauchy-Schwarz inequality that
\bdmal
   \norm{R_2v}_\X 
   &\,\leq\, 2C_3' \int_{\R^d}\frac{1}{\varrho(x')}\,|v(x')|\dx'
             \,+\, 2C_3' \sup_{x\in\R^d}
                         \int_{\R^d}\frac{1}{\varrho(x'-x)}\,|v(x')|\dx'\\[1ex]
   &\,\leq\, 4C_3'\sqrt{c_\varrho}\,\norm{v}_{L^2(\R^d)}\,,
\edmal
with $c_\varrho$ of \req{crho}.
This shows that $R_2\in{\cal L}(L^2(\R^d),\X)$.
Concerning $R_3$, we first conclude from Lemma~\ref{Lem:Hank18b} and 
Lemma~\ref{Lem:fundamental} that
\bdmal
   e^{\beta u(x)}\left|\int_{\R^d} \eta(x'',x''+x',x,0)\dx''\right|
   &\,\leq\, C_4' \Bigl(\frac{1}{\varrho}*\frac{1}{\varrho}(x+x')
                        \,+\, \frac{1}{\varrho}*\frac{1}{\varrho}(x-x')
                        \,+\, \frac{4c_\varrho}{\varrho(x')} 
                  \Bigr)\\[1ex]
   &\,\leq\, C_4' \Bigl(\frac{2^{\alpha+1}c_\varrho}{\varrho(x+x')}
                        \,+\, \frac{2^{\alpha+1}c_\varrho}{\varrho(x-x')}
                        \,+\, \frac{4c_\varrho}{\varrho(x')} 
                  \Bigr)\,,
\edmal
and hence, we obtain, similar to $R_2$, that $R_3\in{\cal L}(L^2(\R^d),\X)$ with
\bdm
   \norm{R_3v}_\X \,\leq\, (2+2^{\alpha+1})C_4'c_\varrho^{3/2}\,\norm{v}_{L^2(\R^d)}\,.
\edm

Finally, using the symmetry in the last two arguments of $\chi^{(3)}$,
we can rewrite \req{nabla-u-rho} in the form
\[
   z\,\partial_z\rho^{(2)}(x) \,=\, 
   2\,\rho^{(2)}(x) \,+\, \int_{\R^d}\chi^{(3)}(x',0,x)\dx'\,,
\]
and hence, it follows from Lemma~\ref{Lem:Hank18b} that 
$z\partial_z\rho^{(2)}\in\X$ with
\[
   \norm{z\,\partial_z\rho^{(2)}}_\X 
   \,\leq\, 2\,\norm{\rho^{(2)}}_\X \,+\, 2 C_3'c_\varrho\,.
\]
Accordingly, we conclude that
\[
   \norm{R_1v}_\X 
   \,\leq\, \frac{1}{2}\frac{1}{\partial_z\rho}\,\sqrt{c_\varrho}\,
            \norm{\partial_z\omega^{(2)}}_\V\norm{v}_{L^2(\R^d)} 
            \norm{z\,\partial_z\rho^{(2)}}_\X 
   \,\leq\, C\norm{v}_{L^2(\R^d)}
\]
for some $C>0$;
note that we have already employed in the proof of Theorem~\ref{Thm:K} that 
$\partial_z\omega^{(2)}\in\V$. 

We thus have shown that $R_1$, $R_2$, and $R_3$ extend to bounded operators
in ${\cal L}(L^2(\R^d),\X)$, and the proof is done.
\end{proof}

Take note that $M$ of \req{MT} fails to extend to ${\cal L}(L^2(\R^d),\X)$
because $Mv$ is unbounded for a generic $v\in L^2(\R^d)$.
Accordingly, $F'(u)$ does also not extend to a bounded operator from 
$L^2(\R^d)$ to $\X$.

\section{The ill-posedness of the inverse Henderson problem}
\label{Sec:illposed}
In the sequel we investigate the invertibility of $F'(u)$ for $u\in\U$ 
in ${\cal L}(\V)$ and in ${\cal L}(L^2(\R^d))$, respectively. 
We mention that it has been shown in \cite{FrHa26} that $F'(u)$ is injective
in $L^2(\R^d)$. Still, as we will see, $F'(u)$ fails to be invertible,
both in ${\cal L}(\V)$ and ${\cal L}(\R^d)$.
In view of the nonlinear (i.e., the original) Henderson problem
to be considered further down we formulate a somehow ``uniform'' 
non-invertibility result of $F'(u)$ for all $u\in\U$.

\begin{theorem}
\label{Thm:FprimeinvLinfty}
Let $u\in\U$ with $\ud\in\ULJ$ and $\eps$ as specified in 
Section~\ref{Sec:Setting}, and let $\rho_0$ be a given density in the gas phase.
Then the operator $F'(u)\in{\cal L}(\V)$ fails to have a bounded inverse.
More precisely, there exists a zero sequence $(\delta_n)_{n\in\N}$, such that
\[
   \norm{F'(u)v_n}_\V \,\leq\, \delta_n\,, \qquad n\in\N\,,
\]
for every $u\in\U$, where the perturbations
\be{vn}
   v_n(x) \,=\, e^{-n^2|x|^2}\,, \qquad x\in\R^d\,,
\ee
form a sequence of increasingly narrow bell functions with 
$\norm{v_n}_\V=1$ for all $n$ sufficiently large.
\end{theorem}

\begin{proof}
Let $u\in\U$ and consider the representation of $F'(u)$ in \req{Fprime}.
The bell functions $v_n$ of \req{vn} satisfy
\be{rhovn}
   0 \,\leq\, \varrho(x)v_n(x) \,\leq\, e^{(\alpha/2-n^2)|x|^2}\,, \qquad 
   x\in\R^d\,,
\ee
and hence,
\[
   \norm{v_n}_\V \,=\, 1 \qquad 
   \text{for every $n\geq n_\alpha:=\sqrt{\alpha/2}$}\,.
\]
At the same time we have
\be{vnL2}
   \norm{v_n}_{L^2(\R^d)} \,=\, \Bigl(\frac{\sqrt{\pi/2}}{n}\Bigr)^{d/2}\,, \qquad
   n\in\N\,.
\ee
It therefore follows from Theorem~\ref{Thm:K} that
\be{Kvn}
  \norm{Kv_n}_\V \,\leq\, C_K \norm{v_n}_{L^2(\R^d)}
  \,=\, C_K \Bigl(\frac{\sqrt{\pi/2}}{n}\Bigr)^{d/2}
\ee
for some $C_K>0$, independent of the particular choice of $u\in\U$.

Next we investigate
\[
   \norm{Mv_n}_\V \,=\, \sup_{x\in\R^d} \varrho(x)\rho^{(2)}(x)v_n(x)\,,
\]
cf.~\req{MT}. Here we utilize the fact that $\rho^{(2)}\in\X$, so that
\be{PropIBI3.1}
   0 \,\leq\, \rho^{(2)}(x) \,\leq\, C_2 e^{-\beta u(x)}\,, \qquad x\in\R^d\,,
\ee
and the same constant $C_2>0$ can be chosen for every $u\in\overline\U$,
because $\overline\U\subset\ULJ$; compare \cite[Remark~3.4]{Hank18a}.
In view of \req{ulow} this provides, in particular, 
a uniform upper bound for $\rho^{(2)}$.
Now let $\delta>0$ be given. Then \req{PropIBI3.1}, together with \req{LJtype},
implies that there exists $r_1\leq r_0$, such that
\be{r1}
   0\,\leq\, \rho^{(2)}(x) \,\leq\,\delta\,, \qquad |x|\leq r_1\,.
\ee
Accordingly, 
\[
   0 \,\leq\, \varrho(x)\rho^{(2)}(x)v_n(x)
     \,\leq\, \delta\,\norm{v_n}_\V \,=\, \delta
   \qquad \text{for $|x|\leq r_1$ and $n\geq n_\alpha$}\,.
\]
On the other hand, using \req{rhovn} it follows that
\[
   0 \,\leq\, \varrho(x)\rho^{(2)}(x)v_n(x)
     \,\leq\, \norm{\rho^{(2)}}_{L^\infty(\R^d)}e^{(\alpha/2-n^2)r_1^2} 
   \qquad \text{for $|x|\geq r_1$ and $n\geq n_\alpha$}\,,
\]   
and hence,
\[
   0 \,\leq\, \varrho(x)\rho^{(2)}(x)v_n(x) \,\leq\, \delta \qquad
   \text{for all $x$ with $|x|\geq r_1$}\,,
\]
provided that $n$ is sufficiently large, independent of the particular choice 
of the pair potential $u\in\U$. We thus have established that
\be{Mvn}
   \norm{Mv_n}_\V\,\leq\,\delta_n'\,, \qquad n\in\N\,,
\ee
for some zero sequence $(\delta_n')_{n\in\N}$ and every $u\in\U$.

Finally, as far as $Tv_n$ is concerned, recall the definition $\phi\in\V$
from \req{phi}, and observe that $\norm{\phi}_\V$ is uniformly bounded 
for $u\in\U$.
We apply Lemma~\ref{Lem:fundamental} with $x_1-x_2=x$ and $x_3-x_2=x'$
and obtain that
\begin{align*}
   \bigl| \varrho(x) (\phi*v_n)(x) \bigr| 
   &\,\leq\, 2^\alpha \int_{\R^d} \bigl(\varrho(x')+\varrho(x-x')\bigr)\,
                        \bigl|\phi(x-x')\bigr|\,v_n(x')\dx'\\[1ex]
   &\,\leq\, 2^\alpha \Bigl(\norm{\phi}_{L^\infty(\R^d)}\norm{\varrho v_n}_{L^1(\R^d)} 
                           \,+\, \norm{\phi}_\V \norm{v_n}_{L^1(\R^d)}\Bigr)\\[1ex]
   &\,\leq\, 2^{\alpha+1} \norm{\phi}_\V \norm{\varrho v_n}_{L^1(\R^d)}
\end{align*}
for every $x\in\R^d$. Using \req{rhovn} again we thus conclude that
\be{Tvn}
   \norm{Tv_n}_\V \,=\, \norm{\phi*v_n}_\V \,\leq\, 
   2^{\alpha+1}\norm{\phi}_\V \Bigl(\frac{\pi}{n^2-n_\alpha^2}\Bigr)^{d/2} \qquad
   \text{for $n\geq n_\alpha$}\,,
\ee
and the right-hand side goes to zero as $n\to\infty$. 
The assertion therefore follows from \req{Fprime}, \req{Kvn}, 
\req{Mvn}, and \req{Tvn}.
\end{proof}

Note that this result implies that small changes 
(on the order of an arbitrarily small size $\delta$ in the norm of $\V$) 
in the right-hand side of the linearized Henderson problem~\req{linHenderson} 
can lead to arbitrarily large modifications of the corresponding solution.
This means that the linearized Henderson problem is ill-posed with respect to 
the topology in $\V$.

As a corollary we conclude that the (nonlinear) inverse Henderson problem
is also ill-posed.

\begin{corollary}
\label{Cor:Henderson}
Let $\ud\in\ULJ$ and $\rho_0$ be a given density in the corresponding
gas phase. Then there exist $\eps'>0$ and pair potentials 
$u_n\in\dom{F}=\U$ with $\norm{u_n-u^\dagger}_\V = \eps'$ and
\bdm
   \norm{F(u_n)-F(u^\dagger)}_\V \,\to\, 0\,, \qquad n\to\infty\,.
\edm
\end{corollary}

\begin{proof}
Let $v_n$ be the bell functions introduced in \req{vn}, 
and let $u_n=u^\dagger+\eps' v_n$ with $0<\eps'<\eps$, where $\eps$ is
the radius of the ball $U_\eps(x^\dagger)$ around $u^\dagger$. Then
\[ 
   \norm{u_n-u^\dagger}_\V \,=\, \eps'\norm{v_n}_\V \,=\,\eps' \,<\, \eps\,,
\]
so that $u_n\in\dom{F}$ for all $n\in\N$. Moreover,
\bdm
   F(u_n)-F(u^\dagger) \,=\, \eps' \int_0^1 F'(\utilde_{t,n})v_n \dt\,,
\edm
where
\bdm
   \utilde_{t,n} \,=\, u^\dagger + t(u_n-u^\dagger)\,, \qquad 0\leq t\leq 1\,,
\edm
and $\norm{\utilde_{t,n}-u^\dagger}_\V=t\eps'\leq\eps'$. It therefore follows from
Theorem~\ref{Thm:FprimeinvLinfty} that
\bdm
   \norm{F(u_n)-F(u^\dagger)}_\V 
   \,\leq\, \eps' \int_0^1 \norm{F'(\utilde_{t,n})v_n}_\V \dt
   \,\leq\, \eps'\delta_n
\edm
for some zero sequence $(\delta_n)_{n\in\N}$, i.e.,
\[
   F(u_n)\,\to\, F(u^\dagger)\,, \qquad n\to\infty\,,
\]
in the norm of $\V$.
\end{proof}

Like for the linearized problem~\req{linHenderson} this
result implies that the original inverse Henderson problem is ill-posed:
The solution of \req{Henderson} does not depend continuously on the given
data.

For ease of completeness we also discuss the invertibility of
$F'(u)\in{\cal L}(L^2(\R^d))$.

\begin{theorem}
\label{Thm:FprimeinvL2}
Let $u\in\U$ and $\rho_0$ be a given density in the corresponding gas phase. 
Then the operator $F'(u)\in{\cal L}(L^2(\R^d))$ 
fails to have a bounded inverse, and $\lambda=0$ belongs to the 
essential spectrum of this operator. 
\end{theorem}

\begin{proof}
It turns out that the same bell functions as in the proof of
Theorem~\ref{Thm:FprimeinvLinfty} can be used to show that $\lambda=0$ 
does belong to the essential spectrum of $F'(u)\in{\cal L}(L^2(\R^d))$.
To see this, consider the normalized Bell functions
\[
   \tvn(x) \,=\, v_n(x)/\norm{v_n}_{L^2(\R^d)}
           \,=\, \Bigl(\frac{n}{\sqrt{\pi/2}}\Bigr)^{d/2} e^{-n^2|x|^2}
\]
for $x\in\R^d$ and $n\in\N$; see \req{vnL2}. 
We first observe that $\tvn\wto 0$ as $n\to\infty$ in the weak topology of
$L^2(\R^d)$. 
To this end let $w\in L^2(\R^d)$ be fixed and $\delta>0$ be arbitrarily chosen.
Then there exists some $r>0$ such that
\[
   \int_{|x|\leq r} |w(x)|^2 \dx \,\leq\, \delta^2\,,
\]
and hence,
\begin{align*}
   \scalp{w,\tvn}_{L^2(\R^d)}
   &\,=\, \int_{|x|\leq r} w(x)\tvn(x)\dx
          \,+\, \int_{|x|>r} w(x)\tvn(x)\dx\\[1ex]
   &\,\leq\, \delta\,\norm{\tvn}_{L^2(\R^d)} 
             \,+\, \norm{w}_{L^2(\R^d)} \Bigl(\frac{n}{\sqrt{\pi/2}}\Bigr)^{d/2}
                   \Bigl(\int_{|x|>r} e^{-2n^2|x|^2}\dx\Bigr)^{1/2}\\[1ex]
   &\,=\, \delta \,+\, \norm{w}_{L^2(\R^d)} 
                       \Bigl(\frac{n}{\sqrt{\pi/2}}\Bigr)^{d/2}
                       \bigl(\sqrt{2}n\bigr)^{-d/2} 
                       \Bigl(\int_{|x'|>\sqrt{2}nr} e^{-|x'|^2}\dx'\Bigr)^{1/2}
          \\[1ex]
   &\,\leq\, 2\delta
\end{align*}
for $n$ sufficiently large. In other words, $\scalp{w,\tvn}_{L^2(\R^d)}\to 0$
as $n$ goes to infinity, which in turn shows that $\tvn\wto 0$.
Since $K\in{\cal L}(L^2(\R^d))$ is compact, the weak convergence $\tvn\wto 0$ 
implies that
\be{Ktvn}
   \norm{K\tvn}_{L^2(\R^d)} \,\to\, 0\,, \qquad n\to\infty\,.
\ee

Using \req{crho} and \req{Tvn} we further have
\be{Ttvn}
\begin{aligned}
   \norm{T\tvn}_{L^2(\R^d)} 
   &\,\leq\, \sqrt{c_\varrho}\, \norm{T\tvn}_\V
    \,=\, \Bigl(\frac{c_\varrho 2^{d/2}}{\pi^{d/2}}\Bigr)^{1/2} n^{d/2}\,
          \norm{Tv_n}_\V \\[1ex]
   &\,=\, O(n^{-d/2})\,, \qquad n\to\infty\,.
\end{aligned}
\ee

Finally, concerning $M\tvn$ we utilize \req{r1} for a given $\delta>0$
to estimate
\begin{align*}
   \norm{M\tvn}_{L^2(\R^d)}^2
   &\,=\, \int_{|x|\leq r_1} \bigl|\rho^{(2)}(x)\tvn(x)\bigr|^2\dx
          \,+\, \int_{|x|>r_1} \bigl|\rho^{(2)}(x)\tvn(x)\bigr|^2\dx \\[1ex]
   &\,\leq\, \delta^2\,\norm{\tvn}_{L^2(\R^d)}^2
             \,+\, \norm{\rho^{(2)}}_{L^\infty(\R^d)}
                   \Bigl(\frac{n}{\sqrt{\pi/2}}\Bigr)^d
                   \int_{|x|>r_1} e^{-2n^2|x|^2}\dx \\[1ex]
   &\,=\, \delta^2 
          \,+\, \frac{1}{(\pi/2)^{d/2}}\,\norm{\rho^{(2)}}_{L^\infty(\R^d)}
                \int_{|x|>nr_1} e^{-2|x'|^2}\dx'\,,
\end{align*}
and the right-hand side is smaller than $2\delta^2$ for $n$ sufficiently large.
This shows that
\[
   \norm{M\tvn}_{L^2(\R^d)} \,\to\, 0\,, \qquad n\to \infty\,,
\]
and together with \req{Ktvn}, \req{Ttvn}, and \req{Fprime} this implies that
\[
   \norm{F'(u)\tvn}_{L^2(\R^d)} \,\to\, 0\,, \qquad n\to\infty\,.
\]
Since $\norm{\tvn}_{L^2(\R^d)}=1$ for every $n\in\N$ we thus have shown that
$\lambda=0$ belongs to the essential spectrum of $F'(u)\in{\cal L}(L^2(\R^d))$.
\end{proof}

\section{The spectrum of the Jacobian}
\label{Sec:resolvent}
As we have seen in the previous section the origin always belongs to the
spectrum of $F'(u) \in {\cal L}(\V)$ for $u\in\U$. 
In the remainder of this paper we are going to enclose the entire spectrum 
of the Jacobian of the Henderson map and estimate the growth of the resolvent 
$(\lambda I-F'(u))^{-1}$ as $\lambda\to 0$ within any sectorial domain
\[
   \Sigma_\theta \,=\, 
   \bigl\{\,\lambda\in\C\,:\,|\!\operatorname{arg}\lambda| < \theta\,\bigr\}\,,
\]
where $0<\theta<\pi$.

\begin{theorem}
\label{Thm:regIMC}
Let $u\in\U$ and assume that the activity $z=z(u;\rho_0,\beta)$ 
associated with the given conditions of temperature and density
satisfies the inequality
\be{z-IBI}
   z \,<\, \frac{1}{1+e}\frac{1}{\cbeta e^{2\beta B+1}}\,.
\ee
Then the spectrum of $F'(u)\in{\cal L}(\V)$ belongs to $\R^-_0$, and for
each $\theta \in (0,\pi)$ there exists a constant $M_\theta$, such that
\be{Thm:regIMC}
   \norm{\bigl(\lambda I-F'(u)\bigr)^{-1}}_{{\cal L}(\V)} 
   \,\leq\, M_\theta/|\lambda|
\ee
for every 
$\lambda\in\Sigma_\theta$.
\end{theorem}

\begin{proof}
We fix some $\theta\in(0,\pi)$, $\lambda\in\Sigma_\theta$, and $y\in\V$. 
As mentioned before, $-F'(u)\in{\cal L}(L^2(\R^d))$ is selfadjoint and positive,
hence there exists a solution $v\in L^2(\R^d)$ of the linear equation
\bdm
   \bigl(\lambda I - F'(u)\bigr)v \,=\, y
\edm
with
\be{v-bd1}
   \norm{v}_{L^2(\R^d)} 
   \,\leq\, \frac{1}{s_\theta}\frac{1}{|\lambda|}\,\norm{y}_{L^2(\R^d)}
   \,\leq\, \frac{\sqrt{c_\varrho}}{s_\theta}\frac{1}{|\lambda|}\,\norm{y}_\V \,,
\ee
where
\[
   s_\theta \,=\, \begin{cases}
                   1\,, & \theta\leq\pi/2\,, \\
                   \sin\theta\,, & \theta > \pi/2\,.
                 \end{cases}
\]
By virtue of \req{Fprime} and \req{MT} we have
\be{v-ident}
   \bigl(\lambda+\beta \rho^{(2)}(x)\bigr) v(x) 
   \,=\, y(x) \,-\, \beta (Tv)(x) \,-\, \beta (Kv)(x)
\ee
for a.e.\ $x\in\R^d$. Let $v_1$ be the solution of
\be{v1}
   \bigl(\lambda+\beta \rho^{(2)}(x)\bigr) v_1(x) \,=\, y(x)\,, \qquad
   x\in\R^d\,.
\ee
Since $\rho^{(2)}$ is nonnegative we deduce that
\be{v1norm}
   \norm{v_1}_{L^\infty(\R^d)} 
   \,\leq\, \frac{1}{s_\theta}\frac{1}{|\lambda|}\,\norm{y}_{L^\infty(\R^d)}
   \,\leq\, \frac{1}{s_\theta}\frac{1}{|\lambda|}\,\norm{y}_{\V}\,.
\ee
On the other hand, for $v_2=v-v_1$ it follows from \req{v-ident} and \req{v1}
for a.e.\ $x\in\R^d$ that
\bdm
   \bigl|(\lambda+\beta\rho^{(2)}(x)\bigr|\,|v_2(x)|
   \,=\, \beta\,\bigl|(Rv)(x)\bigr|
\edm   
with $R$ of \req{R}, and hence, we deduce from Theorem~\ref{Thm:R} and
\req{v-bd1} the inequality
\bdm
   \bigl|(\lambda+\beta\rho^{(2)}(x)\bigr|\,|v_2(x)|
   \,\leq\, \beta e^{-\beta u(x)} C_R \norm{v}_{L^2(\R^d)}
   \,\leq\, \beta e^{-\beta u(x)}\,\frac{\sqrt{c_\varrho}C_R}{s_\theta} 
            \frac{1}{|\lambda|}\,\norm{y}_\V\,,
\edm
where $C_R$ is the norm of $R$ in ${\cal L}(L^2(\R^d),\X)$. Since 
\bdm
   |\lambda+\beta\rho^{(2)}(x)|\,\geq\, s_\theta\,\beta\rho^{(2)}(x)
\edm
this implies that
\bdm
   e^{\beta u(x)}\rho^{(2)}(x)\,|v_2(x)| \,\leq\, 
   \frac{\sqrt{c_\varrho}C_R}{s_\theta^2}\frac{1}{|\lambda|}\,\norm{y}_\V\,.
\edm
Under the given bound~\req{z-IBI} for the activity 
it has been shown in \cite[Proposition~3.1]{Hank18} that there exists 
$\delta>0$, such that
\be{lowerbound}
   e^{\beta u(x)}\rho^{(2)}(x) \,\geq\, \delta 
   \qquad \text{for all} \ x\in\R^d\,.
\ee
It therefore follows that
\bdm
   \norm{v_2}_{L^\infty(\R^d)} 
   \,\leq\, \frac{\sqrt{c_\varrho}C_R}{\delta s_\theta^2}
            \frac{1}{|\lambda|}\,\norm{y}_\V\,,
\edm
and together with \req{v1norm} we obtain the upper bound
\be{v-bd2}
   \norm{v}_{L^\infty(\R^d)} 
   \,\leq\, \frac{C_\theta}{|\lambda|}\,\norm{y}_\V
\ee
with a constant $C_\theta$ which is independent of 
$\lambda\in\Sigma_\theta$ and $y\in\V$.

Finally we use \req{omega2} to rewrite~\req{v-ident} in the form
\be{v-ident2}
   \Bigl(T+\rho_0^2I+\frac{\lambda}{\beta} I\Bigr)v \,=\, 
   \frac{1}{\beta}\,y \,-\, Kv \,-\, \omega^{(2)} v \,=:\, \phitilde\,.
\ee
Using Theorem~\ref{Thm:K} and the fact that $\omega^{(2)}\in\V$, 
the right-hand side of \req{v-ident2} also belongs to $\V$ with
\bdm
   \norm{\phitilde}_\V 
   \,\leq\, \frac{1}{\beta}\,\norm{y}_\V  
            \,+\, C_K\norm{v}_{L^2(\R^d)}
            \,+\, \norm{\omega^{(2)}}_\V \norm{v}_{L^\infty(\R^d)}\,,
\edm
where $C_K$ is the norm of $K$ in ${\cal L}(L^2(\R^d),\V)$,
and hence, it follows from \req{v-bd1} and \req{v-bd2} that there exists 
a uniform constant $C'_\theta>0$ with
\be{w-bd}
   \norm{\phitilde}_\V 
   \,\leq\, \frac{C'_\theta}{|\lambda|}\,\norm{y}_\V\,.
\ee
The operator $T$ is a convolution operator with convolution kernel
$\phi\in\V$ given by \req{phi}. 
As shown in \cite{DHI20} the shifted operator $T+\gamma I$ with
$\gamma\neq 0$ on the left-hand side of \req{v-ident2} has a bounded inverse 
in ${\cal L}(\V)$, if and only if $-\gamma$ does not belong to the values
of the Fourier transform of the convolution kernel. For the particular $T$
of \req{MT} the invertibility of the corresponding operator in \req{v-ident2}
is therefore equivalent to the condition
\be{thirdcriterion}
   \widehat\phi(\xi) + \rho_0^2
   \,=\, \bigl(\widehat{\omega^{(2)}}(\xi)+\rho_0\bigr)^2 
   \,\neq\, -\frac{\lambda}{\beta} \qquad
   \text{for all}\ \xi\in\R\,.
\ee
Since $\omegahat^{(2)}$ is real-valued this is the case because of our
choice of $\lambda$, and therefore the solution $v$ of \req{v-ident2} 
does indeed belong to $\V$ and depends continuously on $y\in\V$.
This proves that $\lambda$ belongs to the resolvent set of 
$F'(u)\in{\cal L}(\V)$.

We further observe that the criterion~\req{thirdcriterion} can be rewritten as
\bdm
   \lambda \,\neq\, -\beta\rho_0^2\, S(\xi)^2 
\edm
in terms of the so-called structure factor
\[
   S(\xi) \,=\, \frac{1}{\rho_0}(\widehat{\omega^{(2)}}(\xi)+\rho_0)
\]
of the particular ensemble under consideration. 
As has been established in \cite{FrHa26}, the structure factor is a 
strictly positive function, and therefore 
$(T+\rho_0^2I+(\lambda/\beta)I)^{-1}\in{\cal L}(\V)$ is 
uniformly bounded by some constant $C''_\theta>0$ 
for all $\lambda\in\Sigma_\theta$. 
It follows that the solution $v$ of \req{v-ident2} satisfies
\[
   \norm{v}_\V \,\leq\, C''_\theta\norm{\phitilde}_\V\,,
\]
and together with \req{w-bd} this proves the assertion~\req{Thm:regIMC}.
\end{proof}

We mention that the constant $M_\theta$ in \req{Thm:regIMC} can be chosen
independent of the particular pair potential $u\in\U$, as long as
the associated activity $z(u;\rho_0,\beta)$ satisfies \req{z-IBI}.

As has been pointed out to us by Claude\footnote{{\tt claude.com}, 
Version Opus~5.5}, 
this additional assumption~\req{z-IBI} can be omitted by using a 
different argument to show the existence of a universal 
lower bound~\req{lowerbound} for a.e.\ $x\in\R^d$, valid for all $u\in\dom F$ 
and all activities $z$ in the gas phase~\req{z}. 
For the ease of completeness we provide the corresponding argument in the
appendix.

\section*{Appendix. A lower bound for the pair distribution function}
\setcounter{section}{1}
\setcounter{equation}{0}
\setcounter{theorem}{0}
\renewcommand{\thesection}{\Alph{section}}
\renewcommand{\thetheorem}{\Alph{theorem}}

In this appendix we provide a proof of the following statement.

\begin{theorem}
\label{Thm:Claude}
Let $u\in\ULJ$ and $z$ satisfy \req{z}. Then there is a constant
$\delta>0$, such that
\be{Claude}
   e^{\beta u(x)}\rho^{(2)}(x) \,\geq\, \delta z^2 \qquad 
   \text{for a.e.\ $x\in\R^d$}\,,
\ee
and this constant can be chosen independent of $u$ and $z$.
\end{theorem}

\begin{proof}
The proof makes use of known properties of the corresponding Gibbs measures
that have not yet been used in the remainder of this paper. 
So we briefly recollect these properties.

A Gibbs measure is a probability distribution on the set of 
particle configurations
\bdm
   \Gamma \,=\, \bigl\{
                   \gamma\subset\R^d\,:\, \#(\gamma\cap\triangle)<\infty\
                   \text{for every bounded set $\triangle\subset\R^d$}
                \bigr\}\,,
\edm
where $\#(\gamma\cap\triangle)$ denotes the number of elements in
$\gamma\cap\triangle$. We write $\E[\,\cdot\,]$ for the expectation under
this probability distribution. The $m$th order distribution function 
$\rho^{(m)}$ can be defined to be the particular function such that 
the expectation value of the observable
\[
   G(\gamma) \,=\, \sum_{x_1\neq\dots\neq x_m\in\gamma} g(x_1,\dots,x_m)\,, \qquad 
   \gamma\in\Gamma\,,
\]
for any nonnegative function $g:(\R^d)^m\to\R^+_0$, $m\in\N$, is given by
\be{rho-m}
   \E\bigl[G\bigr] \,=\, \int_{(\R^d)^m} g(\xx_m) \rho^{(m)}(\xx_m)\dxx_m\,,
\ee
where we have made use of the abbreviation $\xx_m=(x_1,\dots,x_m)$.
When $m=2$, which is the relevant case in the sequel, 
the multivariate GNZ-equation 
(Georgii-Nguyen-Zessin~\cite{Georgii76,Zessin79}) further states that
\begin{align}\label{eq:MGNZ}
    \E\bigl[G\bigr] 
    \,=\,
    \E\left[ z^2\int_{(\R^d)^2} g(x,y)
             e^{-\beta u(x-y)-\beta W(x\mid \gamma)-\beta W(y\mid\gamma)}\dx\dy\right], 
\end{align}
where 
\be{W}
   W(x|\gamma) \,=\, \sum_{y\in\gamma} u(x-y)
\ee
is the interaction energy of a fictitious particle at the position $x\in\R^d$ 
with a given configuration $\gamma\in\Gamma$; this interaction energy is taken
to be $+\infty$, whenever the series~\req{W} does not converge absolutely.
From \req{rho-m} and \req{MGNZ} it follows readily that
\be{cavity}
   e^{\beta u(x)}\rho_2(x)
   \,=\, z^2\,\E\bigl[ e^{-\beta W(x\mid \gamma)-\beta W(0|\gamma)}\bigr]
   \qquad \text{for a.e.\ $x\in\R$}\,.
\ee
In view of \req{Claude} the goal is therefore to find a lower bound for the 
expectation value on the right-hand side of \req{cavity} for an arbitrary
value of $x$.

Let $\K$ be the union of two balls of radius $r_0$ around the origin
and any particular choice of $x$, respectively, and consider the event
\be{A}
   A \,=\, \{\gamma\in\Gamma\,:\, \gamma\cap\K=\emptyset\}\,.
\ee
Denote by $\P(A)$ the probability that $A$ holds true, and assume for the
moment that 
\be{Claude-tmp2}
   \P(A)\,\geq\,p \,>\, 0\,.
\ee 
For $\gamma\in A$ it follows from \req{LJtype} that 
\bdm
   \bigl|\,\beta W(x|\gamma)+\beta W(0|\gamma)\,\bigr|
   \,\leq\, C_0''\beta\Bigl( \sum_{y\in\gamma} \frac{1}{\varrho(x-y)} 
                             \,+\, \sum_{y\in\gamma}\frac{1}{\varrho(y)}\Bigr)
\edm
for some $C_0''>0$, independent of $x$, $z$, and $u$, and hence, 
\req{rho-m} with $m=1$ gives
\bdmal
   &\E\Bigl[\,\bigl|\beta W(x|\gamma)+\beta W(0|\gamma)\bigr|\,1_A(\gamma)\,\Bigr]
    \\[1ex]
   &\qquad
    \leq\, C_0''\beta\,
             \E\Bigl[\,\sum_{y\in\gamma} \frac{1}{\varrho(x-y)} 
                     \,+\, \sum_{y\in\gamma}\frac{1}{\varrho(y)}\,\Bigr]
    \,=\, 2C_0''\beta\rho c_\varrho
\edmal
because $\rho^{(1)}=\rho$ is constant.
Accordingly, Jensen's inequality yields
\begin{align}
\nonumber
   \E\bigl[ e^{-\beta W(x\mid \gamma)-\beta W(0|\gamma)}\bigr]
   &\,\geq\, \E\bigl[ e^{-\beta W(x\mid \gamma)-\beta W(0|\gamma)}1_A(\gamma)\bigr]
             \\[1ex]
\nonumber
   &\,=\, \P(A)\,\E\Bigl[\,e^{-\beta W(x\mid \gamma)-\beta W(0|\gamma)}
                           \,\frac{1_A(\gamma)}{\P(A)}\,\Bigr]\\[1ex]
\nonumber
   &\,\geq\, \P(A)\, \exp
              \left(-\E\Bigl[\,\bigl(\beta W(x|\gamma)+\beta W(0|\gamma)\bigr)
              \frac{1_A(\gamma)}{\P(A)}\,\Bigr]\right)\\[1ex]
\label{eq:Claude-tmp1}
   &\,\geq\, \P(A)\, \exp\Bigl(-\frac{2C_0''\beta c_{\varrho}}{\P(A)}\Bigr)\,.
\end{align}
Since the right-hand side of \req{Claude-tmp1} is an increasing function
of $\P(A)$ it follows from \req{cavity}, \req{Claude-tmp1}, and 
\req{Claude-tmp2} that 
\bdm
   e^{\beta u(x)}\rho_2(x) 
   \,\geq\, z^2 p\,\exp\Bigl(-\frac{2C_0''\beta c_{\varrho}}{p}\Bigr)\,.
\edm
Therefore the assertion \req{Claude} holds true, 
if a positive value of $p$ can be found for \req{Claude-tmp2}, which is
independent of $x\in\R^d$, $u\in\ULJ$, and the activity $z$ in \req{z}.

From \req{rho-m} with
\bdm
   g(\xx_m) \,=\, \prod_{i=1}^m 1_\K(x_i)\,, \qquad m\in\N\,,
\edm
it follows that 
\bdm
   \E\Biggl[\sum_{x_1\neq\dots\neq x_m\in\gamma}\prod_{i=1}^m 1_\K(x_i)\Biggr] \,=\, \int_{\K^m} \rho^{(m)}(\xx_m)\dxx_m\,,
\edm
and hence,
\bdm
   \P(A) \,=\, \E\left[\prod_{y\in\gamma} \bigl(1-1_\K(y)\bigr)\right]  
   \,=\, 1 + \sum_{m=1}^\infty \frac{(-1)^m}{m!}
                \int_{\K^m} \rho^{(m)}(\xx_m)\dxx_m
\edm
because $\rho^{(m)}$ is invariant with respect to permutations 
of its arguments. For $t\in\C$ let
\be{h}
   h(t) \,=\, 1 + \sum_{m=1}^\infty \frac{(-t)^m}{m!}
                \int_{\K^m} \rho^{(m)}(\xx_m)\dxx_m\,.
\ee
Since the distribution functions $\rho^{(m)}$ satisfy a Ruelle bound
\[
   \norm{\rho^{(m)}}_{L^\infty(\R^d)} \,\leq\, \xi^m\,, \qquad m\in\N\,,
\]
for some $\xi=\xi(\beta,z,u)>0$ under the given assumptions on $u\in\ULJ$ 
and the activity $z$, cf.~Ruelle~\cite{Ruel70}, this function $h$
is an entire function with $h(0)=1$ and
\be{h1}
   h(1) \,=\, \P(A)\,.
\ee

As the correlation functions are related to the Ursell functions by
\begin{align*}
    \rho^{(m)} (x_1,\dots,x_m) 
    =
    \sum_{k=1}^m \sum_{\pi \in \Pi_{k}^m}
    \prod_{l=1}^k \omega^{(|\pi_l|)}(\xx_{\pi_l})
\end{align*}
where $\Pi_{k}^m$ is the set of partitions of the $m$ variables $x_1,\dots,x_m$ 
into $k$ nonempty subsets $\xx_{\pi_1},\dots,\xx_{\pi_k}$, 
it follows from Ruelle calculus (cf., \cite{Ruel69,BoRe14}) 
that $\log h$ is well-defined for small $t$, and is given by
\be{logh}
   \log h(t) \,=\, \sum_{m=1}^\infty \frac{(-t)^m}{m!}
                      \int_{\K^m}\omega^{(m)}(\xx_m)\dxx_m\,.
\ee
Inserting \req{omega-m} one can rewrite
\bdmal
   &\log h(t) \,=\,\\[1ex]
   &\quad\sum_{m=1}^\infty \frac{(-t)^m}{m!}
                   \int_{\K^m} 
                      \sum_{n=m}^\infty \frac{z^n}{(n-m)!}
                 \int_{(\R^d)^{n-m}} \sum_{\gC\in \gCC_n} \prod_{(i,j)\in\gC} f(x_i-x_j)
                      \dxx_{m,n}\dxx_m\,,
\edmal
where $\dxx_{m,n}$ is short-hand notation for $\dx_{m+1}\dots\dx_n$.
To show that this series is uniformly convergent for small $|t|$
one can apply the tree-graph inequality~\req{treegraph} and similar arguments
as in Section~\ref{Sec:omega}. This yields
\bdmal
   \log h(t)
   &\,\leq\, \sum_{m=1}^\infty \frac{|t|^m}{m!}
             \int_\K \left(\sum_{n=m}^\infty \frac{z^n}{(n-m)!}
             \int_{(\R^d)^{n-1}}
                \Biggl| \sum_{\gC\in \gCC_n} \prod_{(i,j)\in\gC} f(x_i-x_j) \Biggr|
             \dxx_{1,n}\right)\dx_1\\[1ex]
   &\,\leq\, \sum_{m=1}^\infty \frac{|t|^m}{m!}
             \int_\K
             \left(\sum_{n=m}^\infty \frac{(ze^{\beta B})^n}{(n-m)!} 
             \sum_{\gT\in\gTT_n}
                \int_{(\R^d)^{n-1}} \prod_{(i,j)\in\gT} \bigl|f(x_i-x_j)\bigr|
             \dxx_{1,n}\right)\dx_1\\[1ex]
   &\,=\, \sum_{m=1}^\infty \frac{|t|^m}{m!}
          \frac{|\K|}{\cbeta} 
          \sum_{n=m}^\infty (z\cbeta e^{\beta B})^n\,\frac{n^{n-2}}{(n-m)!}\\[1ex]
   &\,\leq\, \sum_{m=1}^\infty \frac{|t|^m}{m!}
             \frac{|\K|}{\cbeta}\,n^{m-2}
             \sum_{n=m}^\infty (z\cbeta e^{\beta B+1})^n\\[1ex]
   &\,=\, \frac{|\K|}{\cbeta} \frac{1}{1-z\cbeta e^{\beta B+1}}
            \sum_{m=1}^\infty (|t|z\cbeta e^{\beta B+1})^m \,\frac{n^{m-2}}{m!}\,,
\edmal
and the latter series converges whenever $|t|<(z\cbeta e^{\beta B+2})^{-1}$.
This shows that for small $|t|$ one can change the order of summation
to obtain
\begin{align}
\nonumber
   \log h(t) 
   &\,=\, \sum_{n=1}^\infty z^n \sum_{m=1}^n \frac{(-t)^m}{m!(n-m)!}
          \int_{\K^m}
          \int_{(\R^d)^{n-m}} \sum_{\gC\in \gCC_n} \prod_{(i,j)\in\gC} f(x_i-x_j)
          \dxx_{m,n}\dxx_m\\[1ex]
\nonumber
   &\,=\, \sum_{n=1}^\infty \frac{z^n}{n!}\sum_{m=1}^n \binom{n}{m}
          \int_{(\R^d)^n} \prod_{i=1}^m(-1_\K(x_i)t)
             \sum_{\gC\in \gCC_n} \prod_{(i,j)\in\gC} f(x_i-x_j)
          \dxx_n\\[1ex]
\label{eq:Claude-tmp3}
   &\,=\, \sum_{n=1}^\infty \frac{z^n}{n!} \int_{(\R^d)^n}
          \left(\prod_{i=1}^n\Bigl(1-1_\K(x_i)t\Bigr)-1\right)
          \sum_{\gC\in \gCC_n} \prod_{(i,j)\in\gC} f(x_i-x_j)
          \dxx_n\,,
\end{align}
where in the final step it is used that the values of the above integrals 
are independent of the order of the variables $x_1$ through $x_m$.

Now let
\be{eps}
   0 \,<\, \eps\,<\, e^{\beta B}-1\,.
\ee
Since
\bdmal
   \prod_{i=1}^n\Bigl(1-1_\K(x_i)t\Bigr)-1
   &\,=\, \bigl(1-1_\K(x_n)t\bigr)\prod_{i=1}^{n-1}\Bigl(1-1_\K(x_i)t\Bigr)-1
          \\[1ex]
   &\,=\, -1_\K(x_n)t\prod_{i=1}^{n-1}\Bigl(1-1_\K(x_i)t\Bigr)
          \,+\, \prod_{i=1}^{n-1}\Bigl(1-1_\K(x_i)t\Bigr)-1\\[1ex]
   &\,=\, \ldots
    \,=\, -\sum_{j=1}^n 1_\K(x_j)t\prod_{i=1}^{j-1}\Bigl(1-1_\K(x_i)t\Bigr)\,,
\edmal
it follows that
\bdm
   \left|\prod_{i=1}^n\Bigl(1-1_\K(x_i)t\Bigr)-1\right|
   \,\leq\, \sum_{j=1}^n (1+\eps) 1_\K(x_j) (1+\eps)^{j-1}
   \,\leq\, (1+\eps)^n \sum_{j=1}^n 1_\K(x_j)
\edm
provided that $|t|<1+\eps$ and $|1-t|<1+\eps$. In particular this condition
is true for any $t$ in a certain neighborhood of the interval $[0,1]$ in the
complex plane. By using the same line of argument as above
it therefore follows that in this neighborhood the series
representation \req{Claude-tmp3} of $\log h(t)$ has the majorant
\bdmal
   &\bigl|\log h(t)\bigr|
    \,\leq\,\sum_{n=1}^\infty \frac{1}{n!} \bigl(z(1+\eps)\bigr)^n n
      \int_\K \int_{(\R^d)^{n-1}}
         \Biggl| \sum_{\gC\in \gCC_n} \prod_{(i,j)\in\gC} f(x_i-x_j)\Biggr|
      \dxx_{1,n}\dx_1\\[1ex]
   &\quad
    \leq\, \sum_{n=1}^\infty \frac{1}{(n-1)!} \bigl(z(1+\eps)e^{\beta B}\bigr)^n
           \int_\K\int_{(\R^d)^{n-1}}
              \sum_{\gT\in\gTT_n}\prod_{(i,j)\in\gT}\bigl|f(x_i-x_j)\bigr|
           \dxx_{1,n}\dx_1\\[1ex]
   &\quad
    \leq\, \frac{|\K|}{\cbeta}
           \sum_{n=1}^\infty 
              \frac{n^{n-2}}{(n-1)!} \bigl(z\cbeta(1+\eps)e^{\beta B}\bigr)^n
    \,\leq\, \frac{|\K|}{\cbeta}
             \sum_{n=1}^\infty \Bigl(\frac{z}{z_0}\frac{1+\eps}{e^{\beta B}}\Bigr)^n
             \\[1ex]
   &\quad
    \leq\, \frac{2|\B|}{\cbeta}
           \sum_{n=1}^\infty \Bigl(\frac{1+\eps}{e^{\beta B}}\Bigr)^n \,,
\edmal
where $\B$ denotes the ball of radius $r_0$ around the origin,
and this majorant converges uniformly because of \req{eps},
Accordingly $\log h$ extends as a holomorphic function
into a small neighborhood of the real interval $[0,1]$, and therefore
$h(t)$ is nonzero in this interval. Moreover,
\bdm
   \P(A) \,=\, h(1) \,\geq\,
   \exp\Bigl(-\frac{2|\B|}{\cbeta}\frac{1+\eps}{e^{\beta B}-(1+\eps)}\Bigr) \,,
\edm
the latter being independent of $x$, $z$, and $u\in\ULJ$.
This establishes~\req{Claude-tmp2}, and the proof is complete.
\end{proof}

\section*{Data availabilty statement}
No datasets were generated or analyzed during the current study.

\section*{Competing interests}
The author has no competing interests to declare that are relevant to the
content of this article.



\begin{thebibliography}{99}
\bibitem{BGM84}
{\sc G.~Benfatto, C.~Gruber, and P.A.~Martin},
   Exact decay of correlations for infinite range continuous systems,
   Helv. Phys. Acta {\bf 57} (1984), pp.~63--85.
\bibitem{BoRe14}
  {\sc V.A.~Boluh and A.~Rebenko},
  An exponential representation for some integrals with respect to the
  Lebesgue-Poisson measure,
  Methods Funct. Anal. Topology.~{\bf 20} (2014), pp.~186--192.
\bibitem{DHI20}
   {\sc F.~Delbary, M.~Hanke, and D.~Ivanizki},
   A generalized Newton iteration for computing the solution of the 
   inverse Henderson problem, 
   Inverse Probl. Sci. Eng.~{\bf 28} (2020), pp.~1166--1190.
\bibitem{DRS20}
   {\sc T.C.~Dorlas, A.L.~Rebenko, and B.~Savoie},
   Correlation of clusters: Partially truncated correlation functions and
   their decay,
   J. Math. Phys.~{\bf 61} (2020), 033303.
\bibitem{DuSo76}
   {\sc M.~Duneau and B.~Souillard},
   Cluster properties of lattice and continuous systems,
   Comm. Math. Phys.~{\bf 47} (1976), pp.~155--166.
\bibitem{FrHa22}
  {\sc F.~Frommer and M.~Hanke},
  A variational framework for the inverse Henderson problem of statistical
  mechanics,
  Lett. Math. Phys.~{\bf 112} (2022), 71.
\bibitem{FrHa26}
  {\sc F.~Frommer and M.~Hanke},
  (Non-)hyperuniformity of second order statistics of point processes,
  arXiv:2507.17350 (2026).
\bibitem{Georgii76}
  {\sc H.-O.~Georgii},
  Canonical and grand canonical Gibbs states for continuum systems,
  Comm.~Math.~Phys.~{\bf 48} (1976), pp.~31--51.
\bibitem{Groe67}
  {\sc J.~Groeneveld},
  Rigorous bounds for the equation of state and pair correlation function
  of classical many-particle systems,
  in T.A.~Bak (ed.),
  \emph{Statistical Mechanics. Foundations and Applications}
  Benjamin, New York (1967), pp.~110--145.
\bibitem{Hank18a}
  {\sc M.~Hanke},
  Fr\'echet differentiability of molecular distribution functions~I. 
  $L^\infty$ analysis,
  Lett. Math. Phys.~{\bf 108} (2018), pp.~285--306.
\bibitem{Hank18b}
  {\sc M.~Hanke},
  Fr\'echet differentiability of molecular distribution functions~II. 
  The Ursell function,
  Lett. Math. Phys.~{\bf 108} (2018), pp.~307--329.
\bibitem{Hank18}
  {\sc M.~Hanke},
  Well-posedness of the Iterative Boltzmann Inversion,
  J. Stat. Phys.~\textbf{170} (2018), pp.~536--553.
\bibitem{Hend74}
  {\sc R.L.~Henderson},
  A uniqueness theorem for fluid pair correlation functions,
  Phys. Lett. A~{\bf 49} (1974), pp.~197--198.
\bibitem{LyLa95}
{\sc A.P.~Lyubartsev and A.~Laaksonen},
   Calculation of effective interaction potentials from radial distribution
   functions: A reverse Monte Carlo approach,
   Phys. Rev. E~{\bf 52} (1995), 3730--3737.
\bibitem{Zessin79}
  {\sc X.X.~Nguyen and H.~Zessin}, 
  Integral and differential characterizations of the Gibbs process,
  Math.~Nachr.~{\bf 88} (1979), pp.~105--115.
\bibitem{RPM03}
{\sc Reith, D., P\"utz, M., M\"uller-Plathe, F.}:
   Deriving effective mesoscale potentials from atomistic simulations.
   J. Comput. Chem.~{\bf 24} (2003), pp.~1624--1636.
\bibitem{RJLKA09}
  {\sc V.~R\"uhle, C.~Junghans, A.~Lukyanov, K.~Kremer, and D.~Andrienko},
  Versatile object-oriented toolkit for coarse-graining applications,
  J. Chem. Theory Comput.~{\bf 5} (2009), pp.~3211--3223.
\bibitem{Ruel69}
  {\sc D.~Ruelle},
  \emph{Statistical Mechanics: Rigorous Results},
  W.A.~Benjamin Publ., New York (1969).
\bibitem{Ruel70}
{\sc D.~Ruelle},
  Superstable interactions in classical statistical mechanics,
  Comm. Math. Phys.~{\bf 18} (1970), pp.~580--584.
\bibitem{Sope96}
  {\sc A.K.~Soper},
  Empirical potential Monte Carlo simulation of fluid structure,
  Chem. Phys.~{\bf 202} (1996), pp.~295--306.
\bibitem{Toth07}
   {\sc T\'{o}th, G.}:
   Interactions from diffraction data: historical and comprehensive overview
   of simulation assisted methods.
   J. Phys: Condens. Matter~{\bf 19} (2007), 335220.
\bibitem{Uelt17}
  {\sc D.~Ueltschi},
  An improved tree-graph bound,
  in R.~Fern\'{a}ndez, S.C. Jansen, D.~Tsagkarogiannis (eds.), 
  \emph{Mini-Workshop: Cluster Expansions: From Combinatorics to Analysis
  through Probability}, Oberwolfach Rep.~\textbf{14} (2017), pp.~443--445.
  \doi{10.4171/OWR/2017/8}.
\end{thebibliography}
\end{document}